\documentclass[11pt,a4paper]{article}
\usepackage[T1]{fontenc}
\usepackage[utf8]{inputenc}
\usepackage[sc]{mathpazo}
\usepackage[margin=2.5cm]{geometry}
\usepackage{amsmath,amssymb,amsthm,mathtools}
\usepackage{booktabs,array,longtable}
\usepackage{graphicx}
\usepackage[separate-uncertainty=true]{siunitx}
\usepackage{xcolor}
\usepackage[numbers,sort&compress]{natbib}
\usepackage[colorlinks=true,linkcolor=teal!70!black,citecolor=teal!70!black,urlcolor=teal!70!black]{hyperref}
\usepackage[nameinlink,capitalise]{cleveref}
\usepackage{microtype}
\usepackage{lineno}
\usepackage{caption}
\newcommand{\rhoc}{1.20}
\newcommand{\ctissue}{3340}
\newcommand{\rhobulk}{360}
\newcommand{\kball}{0.20}
\newcommand{\hball}{11}
\newcommand{\bball}{3.0}
\newcommand{\mbee}{0.1}
\newcommand{\Biot}{1.65}
\newcommand{\alphaball}{1.66}
\newcommand{\kappaball}{9.15}
\newcommand{\tauintact}{18.2}

\newcommand{\rhocratio}{2.35}

\newcommand{\PwarmEsch}{35}
\newcommand{\PflightEsch}{48}
\newcommand{\PforagerStab}{53}
\newcommand{\hconvMin}{5.1}
\newcommand{\hconvMax}{6.6}
\newcommand{\hradMin}{5.8}
\newcommand{\hradMax}{6.2}
\newcommand{\htotMin}{10.9}
\newcommand{\htotMax}{12.8}
\newcommand{\RaMin}{0.8}
\newcommand{\RaMax}{3.9}
\newcommand{\verifFVmax}{0.004}
\newcommand{\verifSteadyMax}{1e-06}
\newcommand{\verifLumpedMax}{7e-06}
\newcommand{\errThetaFifty}{2.9e-04}
\newcommand{\errTFifty}{3.10}

\newcommand{\rmseMzeroHos}{1.30}
\newcommand{\aicMzeroHos}{62}
\newcommand{\nHos}{105}

\newcommand{\nbeesHos}{407}

\newcommand{\himpliedMzeroHos}{258}
\newcommand{\kapparatioMzeroHos}{23.5}
\newcommand{\rmseMoneHos}{1.24}
\newcommand{\aicMoneHos}{52}

\newcommand{\TrefMoneHos}{43.0}

\newcommand{\rmseMtwoHos}{0.39}
\newcommand{\aicMtwoHos}{-188}

\newcommand{\aMtwoHos}{0.190}
\newcommand{\seaMtwoHos}{0.007}
\newcommand{\muMtwoHos}{0.0159}
\newcommand{\semuMtwoHos}{0.0009}
\newcommand{\TrefMtwoHos}{47.0}
\newcommand{\seTrefMtwoHos}{0.2}
\newcommand{\deltaMtwoHos}{0.0029}

\newcommand{\PmaxMtwoHos}{63}

\newcommand{\muoverkappaMtwoHos}{17.4}
\newcommand{\deltaminMtwoHos}{0.18}
\newcommand{\rmseMthreeHos}{0.43}
\newcommand{\aicMthreeHos}{-169}

\newcommand{\muMthreeHos}{0.0137}

\newcommand{\TrefMthreeHos}{47.3}

\newcommand{\PinitMthreeHos}{118}

\newcommand{\deltaminMthreeHos}{0.18}
\newcommand{\rmseStwoHos}{0.43}
\newcommand{\aicStwoHos}{-169}

\newcommand{\muStwoHos}{0.0146}

\newcommand{\TrefStwoHos}{45.7}

\newcommand{\deltaminStwoHos}{0.17}
\newcommand{\rmseMzeroOno}{1.86}
\newcommand{\aicMzeroOno}{80}
\newcommand{\nOno}{60}

\newcommand{\bfitOno}{2.55}

\newcommand{\himpliedMzeroOno}{161}
\newcommand{\kapparatioMzeroOno}{14.6}
\newcommand{\rmseMoneOno}{1.85}
\newcommand{\aicMoneOno}{82}

\newcommand{\TrefMoneOno}{45.3}

\newcommand{\rmseMthreeOno}{0.63}
\newcommand{\aicMthreeOno}{-48}

\newcommand{\muMthreeOno}{0.0073}
\newcommand{\semuMthreeOno}{0.0005}
\newcommand{\TrefMthreeOno}{52.4}
\newcommand{\seTrefMthreeOno}{0.5}
\newcommand{\deltaMthreeOno}{0.0051}

\newcommand{\muoverkappaMthreeOno}{6.8}
\newcommand{\deltaminMthreeOno}{0.31}
\newcommand{\rmseStwoOno}{0.64}
\newcommand{\aicStwoOno}{-46}

\newcommand{\muStwoOno}{0.0082}

\newcommand{\TrefStwoOno}{49.0}

\newcommand{\deltaminStwoOno}{0.27}
\newcommand{\dAICdriftHos}{241}
\newcommand{\dAICdriftOno}{127}
\newcommand{\maxslopeHos}{11.0}

\newcommand{\PminHos}{64}
\newcommand{\excessLumpedHos}{210}
\newcommand{\excessSphereHos}{384}
\newcommand{\tfiftyHos}{2.6}

\newcommand{\PholdHos}{6.3}
\newcommand{\heatholdratioHos}{10}
\newcommand{\maxslopeOno}{8.4}

\newcommand{\PminOno}{50}
\newcommand{\excessLumpedOno}{138}
\newcommand{\excessSphereOno}{235}
\newcommand{\tfiftyOno}{3.1}

\newcommand{\PholdOno}{7.2}
\newcommand{\heatholdratioOno}{7}
\newcommand{\Pholdmin}{5.6}
\newcommand{\Pholdmax}{9.5}
\newcommand{\abrolSDlo}{1.0}
\newcommand{\abrolSDhi}{1.9}
\newcommand{\abrolRangeLo}{4.8}
\newcommand{\abrolRangeHi}{6.5}
\newcommand{\sugPredLo}{51.9}
\newcommand{\sugPredHi}{59.7}
\newcommand{\sugPredLumpedHi}{54.5}
\newcommand{\ceranaMean}{45.9}
\newcommand{\ceranaMin}{45.2}
\newcommand{\ceranaMax}{46.1}
\newcommand{\melliferaMean}{43.8}
\newcommand{\melliferaMin}{42.8}
\newcommand{\melliferaMax}{44.5}

\newcommand{\ellStwoHos}{3.4}
\newcommand{\ThetaStwoHos}{79}
\newcommand{\ratioStwoHos}{0.83}

\newcommand{\ellStwoOno}{4.5}
\newcommand{\ThetaStwoOno}{32}
\newcommand{\ratioStwoOno}{0.78}
\newcommand{\ratioUnreg}{0.55}
\newcommand{\taubreakHosBall}{3.6}

\newcommand{\taubreakOnoBall}{5.7}
\newcommand{\excessA}{2.0}

\newcommand{\excessB}{4.1}

\newcommand{\excessC}{1.5}

\newcommand{\rmseApas}{0.88}

\newcommand{\rmseAbur}{0.55}

\newcommand{\tauoneAbur}{130}

\newcommand{\rmseBpas}{1.90}

\newcommand{\rmseBbur}{0.45}

\newcommand{\tauoneBbur}{260}

\newcommand{\rmseCpas}{0.87}

\newcommand{\rmseCburfix}{0.22}

\newcommand{\tauoneCburfix}{100}

\newcommand{\dAIChornetA}{191}
\newcommand{\dAIChornetB}{253}
\newcommand{\dAIChornetC}{95}

\newcommand{\jrmseballfree}{0.43}
\newcommand{\jrmsethoraxfree}{0.39}

\newcommand{\jrmsethoraxcal}{0.53}

\newcommand{\energyHornetMin}{8}
\newcommand{\energyHornetMax}{21}
\newcommand{\pspecHornetMin}{131}
\newcommand{\pspecHornetMax}{213}
\newcommand{\tauHornetMin}{1.7}
\newcommand{\tauHornetMax}{4.9}
\newcommand{\TthoraxTpA}{41}
\newcommand{\TthoraxTpB}{40}
\newcommand{\pspecWarmEsch}{350}
\newcommand{\pspecFlightEsch}{480}
\newcommand{\CTmaxActKafer}{44.9}
\newcommand{\CTmaxKafer}{45.3}
\newcommand{\boutKafer}{2.5}
\newcommand{\boutKaferMax}{3.6}
\newcommand{\dAICceilHos}{19}
\newcommand{\driftTotHos}{4.6}
\newcommand{\droopHos}{1.4}
\newcommand{\driftTotOno}{7.2}
\newcommand{\droopOno}{3.5}
\newcommand{\PminHosRlo}{64}
\newcommand{\PminHosRhi}{66}
\newcommand{\dTcsStwoHos}{4.1}
\newcommand{\dTcsFixHos}{10.8}
\newcommand{\dTcsStwoOno}{5.3}
\newcommand{\dTcsFixOno}{9.8}
\newcommand{\coreOuterMin}{3.2}
\newcommand{\coreOuterMax}{4.7}
\newcommand{\rsrmseLocalHos}{0.40}
\newcommand{\rsaicLocalHos}{-180}
\newcommand{\rsdeltaLocalHos}{0.23}

\newcommand{\rsPmaxLocalHos}{60}

\newcommand{\rsPcoreLocalHos}{0.0}
\newcommand{\rsPouterLocalHos}{4.8}
\newcommand{\rsdTLocalHos}{4.1}

\newcommand{\rsrmseCentralHos}{0.41}
\newcommand{\rsaicCentralHos}{-177}
\newcommand{\rsdeltaCentralHos}{0.14}

\newcommand{\rsPmaxCentralHos}{63}

\newcommand{\rsPcoreCentralHos}{2.7}
\newcommand{\rsPouterCentralHos}{2.7}
\newcommand{\rsdTCentralHos}{9.6}

\newcommand{\rsrmseTwozoneHos}{0.39}
\newcommand{\rsaicTwozoneHos}{-188}
\newcommand{\rsdeltaTwozoneHos}{0.18}

\newcommand{\rsPmaxTwozoneHos}{62}

\newcommand{\rsPcoreTwozoneHos}{0.7}
\newcommand{\rsPouterTwozoneHos}{4.8}
\newcommand{\rsdTTwozoneHos}{4.5}

\newcommand{\rsDeltaTwozoneHos}{1.4}
\newcommand{\rsrmseCoreHos}{0.39}
\newcommand{\rsaicCoreHos}{-189}
\newcommand{\rsdeltaCoreHos}{0.19}

\newcommand{\rsPmaxCoreHos}{61}

\newcommand{\rsPcoreCoreHos}{18.7}
\newcommand{\rsPouterCoreHos}{0.0}
\newcommand{\rsdTCoreHos}{17.7}

\newcommand{\rsrmseLocalOno}{0.60}
\newcommand{\rsaicLocalOno}{-51}
\newcommand{\rsdeltaLocalOno}{0.30}

\newcommand{\rsPmaxLocalOno}{59}

\newcommand{\rsPcoreLocalOno}{0.0}
\newcommand{\rsPouterLocalOno}{4.8}
\newcommand{\rsdTLocalOno}{4.6}

\newcommand{\rsrmseCentralOno}{0.76}
\newcommand{\rsaicCentralOno}{-22}
\newcommand{\rsdeltaCentralOno}{0.25}

\newcommand{\rsPmaxCentralOno}{52}

\newcommand{\rsPcoreCentralOno}{3.0}
\newcommand{\rsPouterCentralOno}{3.0}
\newcommand{\rsdTCentralOno}{8.4}

\newcommand{\rsrmseTwozoneOno}{0.54}
\newcommand{\rsaicTwozoneOno}{-61}
\newcommand{\rsdeltaTwozoneOno}{0.42}

\newcommand{\rsPmaxTwozoneOno}{63}

\newcommand{\rsPcoreTwozoneOno}{17.8}
\newcommand{\rsPouterTwozoneOno}{0.0}
\newcommand{\rsdTTwozoneOno}{15.6}

\newcommand{\rsDeltaTwozoneOno}{25.0}
\newcommand{\rsrmseCoreOno}{0.51}
\newcommand{\rsaicCoreOno}{-72}
\newcommand{\rsdeltaCoreOno}{0.50}

\newcommand{\rsPmaxCoreOno}{62}

\newcommand{\rsPcoreCoreOno}{19.6}
\newcommand{\rsPouterCoreOno}{0.0}
\newcommand{\rsdTCoreOno}{16.6}

\newcommand{\rsrmseMinHos}{0.39}
\newcommand{\rsrmseMaxHos}{0.41}
\newcommand{\rsdeltaMinHos}{0.14}
\newcommand{\rsdeltaMaxHos}{0.23}
\newcommand{\rsTsurfMinHos}{26}
\newcommand{\rsTsurfMaxHos}{40}
\newcommand{\rsdTMinHos}{4}
\newcommand{\rsdTMaxHos}{18}
\newcommand{\rsdAICcoreLocalHos}{9}
\newcommand{\rscutCoreHos}{3}
\newcommand{\rsrmseMinOno}{0.51}
\newcommand{\rsrmseMaxOno}{0.76}
\newcommand{\rsdeltaMinOno}{0.25}
\newcommand{\rsdeltaMaxOno}{0.50}

\newcommand{\rsdAICcoreLocalOno}{21}

\newcommand{\rsPmaxMin}{52}
\newcommand{\rsPmaxMax}{63}
\newcommand{\rsPmeanMin}{2.2}
\newcommand{\rsPmeanMax}{4.3}
\newcommand{\rsTrefMin}{46}
\newcommand{\rsTrefMax}{59}
\newcommand{\rssensdRMSE}{0.06}
\newcommand{\rscheckFV}{0.0002}
\newcommand{\rsfloorEnd}{1.0}
\newcommand{\rhoBestHos}{0.59}
\newcommand{\nEffHos}{27}
\newcommand{\rhoNoDriftMinHos}{0.93}
\newcommand{\rhoNoDriftMaxHos}{0.95}
\newcommand{\rhoBestOno}{0.76}
\newcommand{\nEffOno}{8}
\newcommand{\rhoNoDriftMinOno}{0.92}
\newcommand{\rhoNoDriftMaxOno}{0.93}

\newcommand{\dAICeffDriftHos}{61}
\newcommand{\dAICeffDriftOno}{15}
\newcommand{\dAICeffCeilHos}{3.6}
\newcommand{\dAICeffFixedHos}{62}
\newcommand{\dAICeffFixedOno}{15}

\newcommand{\dAICeffSchemeMax}{3.8}
\newcommand{\dAICeffSchemeSpread}{6.6}
\newcommand{\hoCut}{20}
\newcommand{\hoCutMin}{15}
\newcommand{\hoCutMax}{25}
\newcommand{\hoNtestHos}{51}

\newcommand{\hoRmseMoneHos}{2.31}
\newcommand{\hoBiasMoneHos}{+2.2}
\newcommand{\hoRmseMtwoHos}{0.38}
\newcommand{\hoBiasMtwoHos}{-0.2}
\newcommand{\hoRmseMthreeHos}{0.48}
\newcommand{\hoBiasMthreeHos}{-0.3}
\newcommand{\hoDriftMinHos}{0.3}
\newcommand{\hoDriftMaxHos}{1.0}
\newcommand{\hoNoDriftMinHos}{2.1}
\newcommand{\hoNoDriftMaxHos}{2.9}

\newcommand{\hoBiasNoDriftMinHos}{+2.0}
\newcommand{\hoBiasNoDriftMaxHos}{+2.8}
\newcommand{\hoNtestOno}{24}

\newcommand{\hoRmseMoneOno}{3.55}
\newcommand{\hoBiasMoneOno}{+3.1}

\newcommand{\hoRmseMthreeOno}{1.58}
\newcommand{\hoBiasMthreeOno}{+1.1}
\newcommand{\hoDriftMinOno}{1.6}
\newcommand{\hoDriftMaxOno}{2.2}
\newcommand{\hoNoDriftMinOno}{3.4}
\newcommand{\hoNoDriftMaxOno}{4.1}
\newcommand{\hoBiasDriftMinOno}{+1.1}
\newcommand{\hoBiasDriftMaxOno}{+2.0}

\newcommand{\tmNshell}{400}
\newcommand{\tmDt}{0.5}
\newcommand{\tmSpread}{0.2}
\newcommand{\tmAhMax}{0.5}
\newcommand{\tmPhighMax}{167}
\newcommand{\tmAhWide}{2}
\newcommand{\tmPhighWide}{668}
\newcommand{\tmTzeroMax}{300}
\newcommand{\tmGridPoints}{3800}
\newcommand{\tmCheckMax}{0.013}
\newcommand{\tmCheckT}{136}
\newcommand{\tmRmseWHos}{0.64}
\newcommand{\tmRmseLHos}{1.24}
\newcommand{\tmTsWHos}{45.2}
\newcommand{\tmTsLHos}{42.6}
\newcommand{\tmGhWHos}{0.147}
\newcommand{\tmGhLHos}{0.152}
\newcommand{\tmGmWHos}{0.017}
\newcommand{\tmGmLHos}{$<0.001$}
\newcommand{\tmPmaintLHos}{$<0.5$}
\newcommand{\tmPhighWHos}{49}
\newcommand{\tmPhighLHos}{51}
\newcommand{\tmPmaintWHos}{6}
\newcommand{\tmPholdWHos}{7}
\newcommand{\tmHoldPctWHos}{79}
\newcommand{\tmTasymWHos}{40.3}
\newcommand{\tmTauHos}{18}

\newcommand{\tmLayerHos}{1.1}
\newcommand{\tmLayerAnHos}{1.2}
\newcommand{\tmFracHighHos}{12}
\newcommand{\tmTcEndLHos}{42.7}

\newcommand{\tmHoRmseWHos}{1.09}
\newcommand{\tmHoBiasWHos}{+0.9}
\newcommand{\tmHoRmseLHos}{2.22}
\newcommand{\tmHoBiasLHos}{+2.1}
\newcommand{\tmKfRmseHos}{0.56}
\newcommand{\tmKfHHos}{1.3}

\newcommand{\tmRmseWOno}{1.26}
\newcommand{\tmRmseLOno}{1.87}
\newcommand{\tmTsWOno}{47.9}
\newcommand{\tmTsLOno}{44.2}
\newcommand{\tmGhWOno}{0.090}
\newcommand{\tmGhLOno}{0.113}
\newcommand{\tmGmWOno}{0.017}
\newcommand{\tmGmLOno}{$<0.001$}
\newcommand{\tmPmaintLOno}{$<0.5$}
\newcommand{\tmPhighWOno}{30}
\newcommand{\tmPhighLOno}{38}
\newcommand{\tmPmaintWOno}{6}
\newcommand{\tmPholdWOno}{8}
\newcommand{\tmHoldPctWOno}{71}
\newcommand{\tmTasymWOno}{41.2}
\newcommand{\tmTauOno}{15}

\newcommand{\tmLayerOno}{1.4}
\newcommand{\tmLayerAnOno}{1.5}
\newcommand{\tmFracHighOno}{17}
\newcommand{\tmTcEndLOno}{44.3}

\newcommand{\tmHoRmseWOno}{3.13}
\newcommand{\tmHoBiasWOno}{+2.6}
\newcommand{\tmHoRmseLOno}{3.42}
\newcommand{\tmHoBiasLOno}{+2.9}
\newcommand{\tmKfRmseOno}{1.07}
\newcommand{\tmKfHOno}{1.8}

\newcommand{\tmWideRmseLOno}{1.85}

\newcommand{\tmGridDiffMax}{0.01}
\newcommand{\tmSpreadDiffMax}{0.01}

\newcommand{\digMedBall}{0.31}

\newcommand{\digMedThorax}{0.47}

\newcommand{\TairHos}{21.8}
\newcommand{\TairOno}{25.0}
\newcommand{\TmaxOno}{46.8}

\newcommand{\dd}{\mathrm{d}}
\newcommand{\e}{\mathrm{e}}
\newcommand{\ind}{\mathbb{1}}
\newcommand{\clip}{\operatorname{clip}}
\newcommand{\Tinf}{T_\infty}
\newcommand{\Tref}{T_{\mathrm{ref}}}
\newcommand{\degC}{\,^\circ\mathrm{C}}
\newcommand{\Ac}{\emph{Apis cerana}}
\newcommand{\Am}{\emph{Apis mellifera}}

\title{\textbf{Are hornet-killing bee balls thermostats?\\ A solvable heat-balance model fitted to field records}}
\author{Gabriel Vian$^{1}$ and Tobias Heimfarth$^{2}$\\[4pt]
\small $^{1}$S\~ao Paulo State University (UNESP), Institute of Theoretical Physics,\\
\small Rua Dr.\ Bento Teobaldo Ferraz 271, Bloco II, 01140-070 S\~ao Paulo, SP, Brazil\\[2pt]
\small $^{2}$Universidade Federal da Fronteira Sul (UFFS),\\
\small Rodovia PR 182, km 466, Primavera, 85770-000 Realeza, PR, Brazil\\[2pt]
\small Corresponding author: Gabriel Vian, gabriel.vian@unesp.br}
\date{}

\begin{document}
\maketitle

\begin{abstract}
\noindent Asian and European honeybees kill predatory hornets by engulfing them in a ball of workers and heating it to about $45\degC$. Whether this plateau is a set point or the bees' maximal output is unknown. We model the ball as a heat-generating sphere losing heat to the air, solve it in closed form for a proportional thermostat with a drifting set point, and fit its single-temperature form to two digitised ball records, one per bee species. In the model, the heating phase implies \PminOno--\PminHos~mW per bee, comparable to flight; kept constant, this power would carry the ball \excessLumpedOno--\excessLumpedHos~K above the air, which suggests that the bees reduce their output after the peak. This thermostat reproduces the records (RMSE \rmseMtwoHos--\rmseMthreeOno~K), including a slow decline that a published numerical model missed. With one sensor per ball, the records cannot show where heat is produced, how cool the surface is, or how much the output falls. In published data the maxima vary little with ball size but differ between bee species, consistent with a set point. The hornet's thorax becomes hotter than its measured surroundings, which shows that the hornet produces heat.
\end{abstract}

\noindent\textbf{Keywords:} thermoregulation; collective behaviour; heat conduction; proportional control; \emph{Apis}; \emph{Vespa}

\section{Introduction}
When a hornet attacks a colony of the Asian honeybee \Ac{}, hundreds of workers can engulf it in a tight ball, shiver their flight muscles and heat the ball to $45$--$47\degC$, which kills the hornet but not the bees~\cite{Ono1987,Ono1995}. The European honeybee \Am{} also forms such balls, which reach lower maxima~\cite{Ono1987,Tan2005,Hosono2017,Arca2014}. The high CO$_2$ and humidity inside the ball lower the hornet's lethal temperature~\cite{Sugahara2009,Sugahara2012}, and balling activates brain regions that also respond to heat alone~\cite{Ugajin2012}.

Temperature records from inside balls show a fast rise, a plateau held for 15--30~min and a slow decline before the ball disperses~\cite{Ono1987,Hosono2017}. Sugahara \emph{et al.}\ left open whether the $\approx46\degC$ plateau is a set point or the bees' maximal capacity~\cite{Sugahara2012}. The question matters: a set point would imply that the bees sense temperature and adjust their heat production, as in the analogy with fever~\cite{Heinrich1993}, whereas a capacity limit would make the ball a simple furnace.

Heat transfer in honeybee clusters has been modelled for swarms and winter clusters~\cite{Myerscough1993,Watmough1995,Basak1996,Ocko2014}, where regulation over hours at moderate temperatures is the issue. For the defensive ball we found a single model, a two-dimensional finite-element study written as a course report~\cite{Shack2021}: it prescribed the bees' heat production as falling with temperature and reproduced the records qualitatively, but missed the slow decline of the plateau and the peak of the hornet's temperature.

Here we write the heat balance of the ball as a heat-generating sphere with a convective boundary, solve it in closed form, and fit its single-temperature form to two field records. Within the assumptions of the model we find that (i) the heating rates imply more heat than the plateau needs. This suggests that the plateau is not a capacity limit. (ii) A proportional thermostat with a slowly drifting set point, solvable in closed form, reproduces the records with parameters that have a direct physical interpretation. (iii) Published contrasts between balls of different size are hard to reconcile with a fixed output per bee, and those between bee species are consistent with a set point. (iv) The hornet's thorax becomes hotter than its measured surroundings, which shows that it produces heat of its own. All records come from a single sensor per ball. The temperature inside the ball away from that sensor, and hence where the heat is produced, is not observed. We state where our conclusions depend on it. Along the way we correct a heat capacity that the only previous model of the ball~\cite{Shack2021} read in the wrong units.

\section{Data and model}
\subsection{Data}
\begin{figure}[t]\centering
\includegraphics[width=\textwidth]{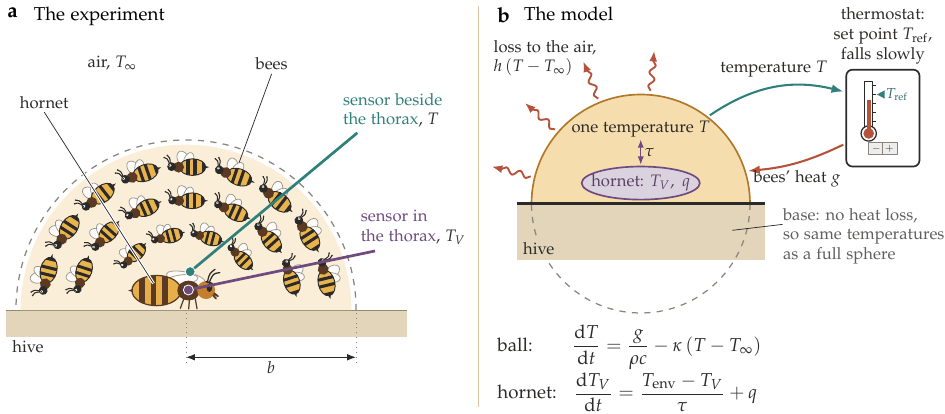}
\caption{\textbf{The defensive ball and the model.} (a) Cross-section of a ball in the experiments of Hosono \emph{et al.}~\cite{Hosono2017}: a mound of bees on the hive, packed around a tethered hornet, with one sensor in its thorax ($T_V$) and one beside it ($T$). Ono \emph{et al.}~\cite{Ono1987} used only a sensor inside the ball. (b) The model: a half sphere of radius $b$ whose base loses no heat, equivalent to a full sphere (dashed), at one temperature $T$, heated by the bees at a rate $g$ per unit volume and losing heat to the air at $\Tinf$. The bees behave as if they compared $T$ with a set point $\Tref$ that falls slowly. The hornet, at $T_V$, exchanges heat with its surroundings, at $T_{\text{env}}$, with time constant $\tau$ and may produce heat of its own, $q$. Drawing not to scale.}
\label{fig:system}
\end{figure}

We digitised four temperature records by code (\cref{app:params}). Hosono \emph{et al.}~\cite{Hosono2017} recorded \Am{} balls around tethered \emph{Vespa simillima xanthoptera} with one sensor inside the hornet's thorax and one mounted on the side of the thorax, next to the bees (``ball''): their Fig.~2A shows a natural ball, Fig.~2B a ball broken by force at the hornet's peak, and Fig.~2C a hornet alone in a glass bottle pre-heated to $\approx45\degC$. \Cref{fig:system} shows the ball, the sensors and the model. Ono \emph{et al.}~\cite{Ono1987} recorded the temperature inside a typical \Ac{} ball (about 250 workers on average) around the same hornet species. Because the bees form the ball around the hornet, we take the sensor next to it (Hosono) and the sensor inside the ball (Ono) to measure the temperature near the centre. Neither study measured the temperature at other depths, and apart from infrared thermography of the visible bees~\cite{Stabentheiner2007,Hosono2017} we found no study of defensive balls that did. Maximum temperatures from five studies~\cite{Ono1987,Sugahara2012,Abrol2006,Hosono2017,Arca2014} were compiled from the papers (\cref{tab:plateaus}).

\subsection{Heat balance of the ball}
As noted above, each record gives a single temperature, so the model that we fit must describe the ball by one temperature. We build it in three steps. We first write the heat-conduction problem for the whole ball, in which the temperature varies with depth. We then average this problem over the volume of the ball, which gives an exact balance of the heat stored in the ball and shows which temperatures it involves. Last, we replace these temperatures by the one that is measured, which gives the model that we fit, and we convert the heating rate that a record gives into heat produced per bee. The main symbols, with their meaning and values, are listed in \cref{app:symbols}.

\emph{The conducting ball.} In the photographs of both studies~\cite{Hosono2017,Ono1987} the ball resembles a half sphere resting on the hive. If its base loses no heat, a half sphere of radius $b$ has the same temperatures as a full sphere of the same radius, because by symmetry no heat crosses the mid-plane of the sphere. We therefore treat the ball as a sphere of radius $b$ made of packed bees, with volumetric heat capacity $\rho c$ and effective conductivity $k$. The bees produce heat at a rate $g$ per unit volume of ball (W\,m$^{-3}$), and the surface loses heat to the air, at $\Tinf$, through a coefficient $h$ that combines convection and radiation. Conservation of energy in a spherical shell, with Fourier's law inside the ball and Newton's law of cooling at its surface (\cref{der:pde}), gives, for the excess temperature $\theta=T-\Tinf$,
\begin{equation}
\rho c\,\partial_t\theta=\frac{k}{r^2}\partial_r\!\left(r^2\partial_r\theta\right)+g,\qquad -k\,\partial_r\theta\big|_{r=b}=h\,\theta(b,t).
\label{eq:pde}
\end{equation}
For any source $g(r,t)$ this problem has an exact solution as a sum of modes (\cref{app:series}; step by step in \cref{der:transform}):
\begin{equation}
\begin{gathered}
\theta(r,t)=\frac{1}{\rho c}\sum_{m\ge1}\frac{X_m(r)}{N_m}\int_0^t\e^{-\alpha\beta_m^2(t-u)}\,\bar g_m(u)\,\dd u,\\
X_m(r)=\frac{\sin\beta_mr}{r},\qquad \bar g_m(u)=\int_0^b g(r,u)\,X_m(r)\,r^2\,\dd r,\qquad \beta_mb\cot\beta_mb=1-\mathrm{Bi}.
\end{gathered}
\label{eq:series}
\end{equation}
Each term of this sum is a mode: a fixed radial shape $X_m(r)$, whose amplitude is fed by the part $\bar g_m$ of the bees' heat that has that shape and decays at its own rate $\alpha\beta_m^2$, where $\alpha=k/\rho c$ is the thermal diffusivity and $N_m$ is a normalising constant (\cref{der:norm}). The first mode has no zero inside the ball and decays most slowly; the $m$-th mode has $m-1$ zeros and decays faster. The rates depend on the Biot number $\mathrm{Bi}=hb/k$, which compares the resistance to conduction inside the ball ($b/k$) with the resistance to heat loss at its surface ($1/h$). We use \eqref{eq:series} for the results on the conducting ball (\cref{sec:local,app:schemes}); its convergence is shown in \cref{app:series}.

\emph{Why we average over the ball.} The volume average is not a result in itself. It is the step that takes us from the conducting ball, whose temperature varies with depth, to a model with a single temperature. When \eqref{eq:pde} is integrated over the volume of the ball (\cref{der:lumped}), conduction drops out, because it only moves heat within the ball. What remains is an exact balance, valid for any temperature profile: the heat stored in the ball changes at the rate at which the bees produce heat minus the rate at which the surface loses it,
\begin{equation}
\rho c\,\frac{\dd\langle\theta\rangle}{\dd t}=\langle g\rangle-\frac{3h}{b}\,\theta(b,t),
\label{eq:balance}
\end{equation}
where $\langle\cdot\rangle$ is the average over the volume and $3/b$ is the ratio of the area of a sphere to its volume. The balance shows that three different temperatures are involved: the mean temperature $\langle\theta\rangle$ sets the heat stored, the surface temperature $\theta(b,t)$ sets the heat lost, and the sensor gives the temperature near the centre.

\emph{The single-temperature model.} The model that we fit assumes that these three temperatures are equal. Writing $g$ for $\langle g\rangle$, \eqref{eq:balance} then becomes
\begin{equation}
\frac{\dd T}{\dd t}=\frac{g}{\rho c}-\kappa\,(T-\Tinf),\qquad \kappa=\frac{3h}{b\rho c},
\label{eq:lumped}
\end{equation}
which we call the single-temperature (lumped) ball: it warms at the rate set by the bees' output and loses its excess temperature at the rate $\kappa$. This assumption needs a justification, because the Biot number alone does not provide one: with $\mathrm{Bi}=\Biot$, a ball heated by a uniform, fixed source would have a surface excess only \ratioUnreg{} of its centre excess (\cref{der:uniform}). We use \eqref{eq:lumped} nevertheless, for three reasons. (i) The records, as already said, cannot constrain a temperature profile. (ii) Within the model, bees that regulate their own temperature make the core of the conducting ball nearly uniform (\cref{sec:local}), and the conducting ball fits the records about as well as \eqref{eq:lumped} (RMSE \rmseStwoHos{} against \rmseMtwoHos~K for \Am{}; \cref{tab:fits}). (iii) For our main argument the approximation is conservative: a surface cooler than the sensor loses less heat than $\kappa(T-\Tinf)$, so the power needed to hold the plateau is overestimated, and a constant output would overshoot the plateau even more (the centre of a conducting ball would settle \excessSphereHos~K above the air, against \excessLumpedHos~K for the single-temperature ball; \cref{sec:capacity}).

\emph{From heating rate to power per bee.} In \eqref{eq:lumped} the bees' output appears only as $g/\rho c$, the rate (K\,s$^{-1}$) at which the bees alone would warm the ball if it lost no heat. A record gives this rate at any instant as the slope of the curve plus the losses, $g/\rho c=\dd T/\dd t+\kappa(T-\Tinf)$. To express it in watts we need the heat capacity. The ball is made of bees, so its heat capacity per unit volume is that of bee tissue, $\rho c=\rho_{\text{bulk}}c$, where $\rho_{\text{bulk}}$ is the mass of bees per unit volume of ball and $c$ is the specific heat of tissue; the air between the bees, whose heat capacity per unit volume is much smaller, adds little. With $n_b=\rho_{\text{bulk}}/m_b$ bees of mass $m_b$ per unit volume, the heat produced per bee, $P=g/n_b$, is
\begin{equation}
P=c\,m_b\,\frac{g}{\rho c}.
\label{eq:Pbee}
\end{equation}
The packing density cancels. \Cref{eq:Pbee} says that a bee producing $P$ would warm its own body, of heat capacity $c\,m_b$, at the rate $P/(c\,m_b)$, and that a ball made of such bees warms at the same rate as long as it loses no heat. It needs only the specific heat and the mass of a honeybee, not the number of bees or the radius of the ball, which the records do not report; the power needed to hold a given temperature does depend on the radius, through $\kappa\propto1/b$. For example, at its steepest the \Am{} record rises by \maxslopeHos~K\,min$^{-1}$; adding the losses at that moment and multiplying by $c\,m_b$ gives \PminHos~mW per bee (\cref{sec:capacity}).

\subsection{Heat-production laws}\label{sec:laws}
\Cref{eq:lumped} needs a rule for the bees' heat output $g$. We compare two rules, both written as the heating rate $g/\rho c$ (K\,s$^{-1}$) that the bees alone would give the ball.

\emph{Furnace.} Every bee produces heat at a constant rate, whatever the temperature: $g/\rho c=a$.

\emph{Thermostat.} The bees behave as if they aimed at a target temperature, the set point $\Tref$, producing heat in proportion to how far the ball is below it:
\begin{equation}
\frac{g}{\rho c}=\clip_{[0,a]}\!\big(\mu\,[\Tref(t)-T]\big),\qquad \Tref(t)=T_{\text{ref},0}-\delta\,(t-t_0)_+ .
\label{eq:thermostat}
\end{equation}
The gain $\mu$ (s$^{-1}$) measures how strongly the bees respond: a ball 1~K below the set point is heated at $\mu$~K\,s$^{-1}$, and $1/\mu$ is the bees' response time. We also write $\mu=\lambda/\rho c$, where $\lambda$ is the same gain per unit volume of ball (W\,m$^{-3}$\,K$^{-1}$). The function $\clip_{[0,a]}(x)=\min\{a,\max\{0,x\}\}$ keeps the output between zero (the model has no active cooling) and a ceiling $a$, the most the bees can produce. We use the same symbol $a$ as for the furnace because in both rules it is the largest heating rate: the furnace produces it all the time, the thermostat only while the ball is far enough below the set point. The set point starts at $T_{\text{ref},0}$ when the ball forms, at time $t_0$, and then falls slowly at a rate $\delta$; the notation $(x)_+=\max\{x,0\}$ means that it does not move before $t_0$. With $\delta=0$ the set point is fixed.

Below the ceiling, \eqref{eq:lumped} with this rule is a linear equation, and with $t'=(t-t_0)_+$ its solution is
\begin{equation}
T(t)=T^*+(T_{\text{init}}-T^*)\e^{-st'}-\frac{\mu\delta}{s}\Big[t'-\frac{1-\e^{-st'}}{s}\Big],\qquad s=\mu+\kappa,\quad
T^*=\frac{\mu T_{\text{ref},0}+\kappa\Tinf}{s}.
\label{eq:closed}
\end{equation}
The first two terms describe a ball that starts at $T_{\text{init}}$ and approaches $T^*$ with time constant $1/s$. Because $T^*$ is a weighted mean of the set point and the air, a proportional thermostat settles a little below its set point, by $\kappa(T_{\text{ref},0}-\Tinf)/s$: it must keep heating to balance the losses. The last term is the drift: once the transient has passed, the ball cools at the constant rate $\mu\delta/s$, slightly slower than the set point falls. With the ceiling, the ball first heats at the fixed rate $a$ and then follows a solution of the same form (\cref{app:lumped}).

\subsection{A local thermostat in the conducting ball}\label{sec:local}
\Cref{eq:lumped} gives the ball a single temperature. To see whether that is justified, we let every bee respond to its own temperature: at radius $r$ the output is $g=\lambda[\Tref(t)-T(r,t)]$. \Cref{eq:pde} then stays linear and is solved by the same series, with each mode now decaying at the rate $s_m=\alpha\beta_m^2+\mu$, the sum of a conduction rate ($\alpha=k/\rho c$ is the thermal diffusivity) and the bees' response rate (\cref{app:spatial}). For a constant set point, the excess temperature at radius $r$ settles at
\begin{equation}
\theta_{\text{ss}}(r)=\theta_{\text{ref}}\Big[1-\frac{hb^2}{k(\zeta b\cosh\zeta b-\sinh\zeta b)+hb\sinh\zeta b}\,\frac{\sinh\zeta r}{r}\Big],
\qquad \zeta=\sqrt{\mu/\alpha},
\label{eq:steady}
\end{equation}
where $\theta_{\text{ref}}=\Tref-\Tinf$. The profile is set by one length, $\ell=1/\zeta=\sqrt{\alpha/\mu}=\sqrt{k/\lambda}$: the distance heat spreads by conduction during the bees' response time $1/\mu$. The thermostat number $\Theta=(b/\ell)^2=\mu b^2/\alpha$ compares it with the radius. If $\Theta$ is small, regulation is slow compared with conduction across the ball: the centre is the hottest point, and the surface excess is $1/(1+\mathrm{Bi}/2)$ of the centre excess, as for a fixed source. If $\Theta$ is large, the core sits close to the set point, and most of the fall in temperature happens in an outer layer a few $\ell$ thick.

\subsection{The hornet}
The hornet is a lumped body in its surroundings: $\dd T_V/\dd t=(T_{\text{env}}-T_V)/\tau+q(t)$, where $q$ is its own heat production divided by its heat capacity. Without heat of its own ($q=0$), its temperature is a weighted average of its initial temperature and the past temperatures of its surroundings, so it can never exceed the highest of them, $T_V(t)\le\max\{T_V(0),\ \sup_{u\le t}T_{\text{env}}(u)\}$ (\cref{app:hornet}; for a conducting body see~\cite{Protter1984}). In this model, a thorax hotter than the running maximum of its surroundings must have been heated from inside. With measured surroundings this holds only if nothing in contact with the hornet is hotter than the sensor. We model $q$ as a Gaussian burst.

\subsection{Parameters and fitting}
The volumetric heat capacity is $\rho c=\rho_{\text{bulk}}c=\rhobulk\times\ctissue=\rhoc\times10^{6}$~J\,m$^{-3}$\,K$^{-1}$, with $c=\ctissue$~J\,kg$^{-1}$\,K$^{-1}$ for insect tissue~\cite{Heinrich1993}. This corrects the value $1422.5$~J\,kg$^{-1}$\,K$^{-1}$ used in~\cite{Shack2021}: Basak \emph{et al.}~\cite{Basak1996} list $C_s=1110$--$1850$ \emph{kJ\,m$^{-3}$\,K$^{-1}$} for four swarms, a volumetric heat capacity whose mean is 1422.5; dividing each value by its swarm's density returns 3.34~kJ\,kg$^{-1}$\,K$^{-1}$ (\cref{app:params}). Natural convection from a sphere~\cite{Churchill1983} plus linearised radiation gives $h=\htotMin$--$\htotMax$~W\,m$^{-2}$\,K$^{-1}$; we use $h=\hball$. For the conductivity we use $k=\kball$~W\,m$^{-1}$\,K$^{-1}$, estimated from the cooling of a cluster of dead bees~\cite{Basak1996}; the effective value in a live ball, where bees move, is not known. Ball radii were not measured: we use $b=\bball$~cm for the \Am{} record (range 2.0--3.4~cm explored) and \bfitOno~cm for Ono's 250 bees, the radius of a full sphere at the assumed packing. From the thermographs in the same study~\cite{Hosono2017} we estimated about 250 bees for the \Am{} ball as well. A half sphere of 250 bees has a radius of 3.2~cm; it loses heat at the same rate as a full sphere of 3.2~cm if its base loses none, and of 2.1~cm if its base loses as much as the rest, so both values of $b$ lie between these limits; $m_b=\mbee$~g~\cite{Esch1960}.

Models were fitted by least squares from the start of each record to the first fall below $40\degC$ after the maximum, the end of the heat-retaining phase as defined by Hosono \emph{et al.}; $\kappa$ was fixed at its physical value ($\kappaball\times10^{-4}$~s$^{-1}$ for $b=3$~cm) and $\Tinf$ at the recorded air temperature. A record identifies only the rates $g/\rho c$ and $\kappa$. We fixed $\kappa$ rather than fitting it because it is set by the physics of heat loss ($h$, $b$ and $\rho c$), which we estimate independently of the records; left free, it absorbs the misfit of a heat-production law, and the fixed-output model then fits the plateau only with a $\kappa$ \kapparatioMzeroOno--\kapparatioMzeroHos{} times its physical value (\cref{sec:capacity,tab:fits}). Models were compared by their fit (RMSE), by whether their residuals show a systematic pattern and by whether their parameters are physically plausible. We also report the Akaike information criterion (AIC)~\cite{Akaike1974}, but only as a descriptive guide. AIC treats each model plus independent Gaussian errors as a statistical model, whereas here the errors come mostly from what the model leaves out and, to a lesser extent, from digitisation: the residuals are autocorrelated (lag-1 autocorrelation \rhoBestHos{} and \rhoBestOno{} for the best fits), and the number of points depends on how finely the figures were digitised. We also give AIC differences recomputed with an effective number of independent points, \nEffHos{} and \nEffOno{} instead of \nHos{} and \nOno{} (\cref{app:aic}), and interpret only differences that stay large. As a test that does not assume independent errors, each single-temperature model was also fitted to the record up to \hoCut~min only and then used to predict the rest, which it had not seen (\cref{app:holdout}, with cuts at \hoCutMin--\hoCutMax~min). Series solutions were verified against finite volumes to \verifFVmax~K (\cref{app:series}). Data, code and every number in the text are available (see Data accessibility).

\section{Results}
\subsection{The heating rate exceeds what the plateau requires}\label{sec:capacity}
\begin{figure}[t]\centering
\includegraphics[width=\textwidth]{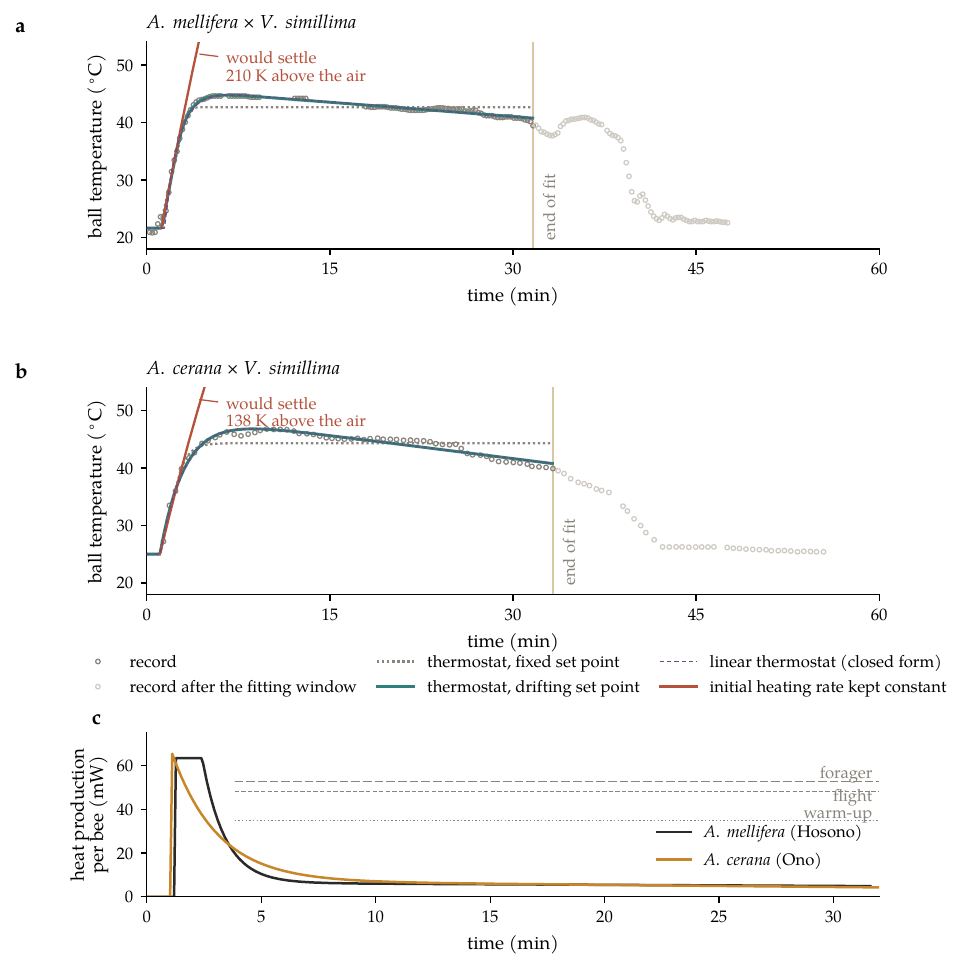}
\caption{\textbf{A drifting thermostat fits both records; a constant output would overshoot.} (a,b) Ball temperature in an \Am{} ball~\cite{Hosono2017} and an \Ac{} ball~\cite{Ono1987} (circles), with fits of a thermostat with fixed set point (dotted), a saturated thermostat with drifting set point (teal) and the linear thermostat in closed form (dashed). Red: the initial heating rate kept constant. Vertical line: end of the fitting window. (c) Heat production per bee implied by the drifting thermostat if all bees share the work (single-temperature ball), $P=c\,m_b\,g/\rho c$; horizontal marks: pre-flight warm-up and flight~\cite{Esch1960}, foraging~\cite{Stabentheiner2012}.}
\label{fig:ball}
\end{figure}

The steepest heating rates are \maxslopeHos~K\,min$^{-1}$ (\Am) and \maxslopeOno~K\,min$^{-1}$ (\Ac). Adding the losses of the single-temperature ball at that moment, \eqref{eq:Pbee} gives at least \PminHos{} and \PminOno~mW for each bee around the sensor, the same order as a bee warming up for flight ($P_{\text{warm}}=\PwarmEsch$~mW), flying ($P_{\text{fly}}=\PflightEsch$~mW)~\cite{Esch1960} or foraging ($P_{\text{for}}=\PforagerStab$~mW)~\cite{Stabentheiner2012}. Kept constant by every bee, that output would settle the single-temperature ball \excessLumpedHos{} and \excessLumpedOno~K above the air (\excessSphereHos{} and \excessSphereOno~K at the centre of a conducting ball) and pass $50\degC$ within \tfiftyHos--\tfiftyOno~min (\cref{fig:ball}a,b, red). A fixed output can reproduce the plateau only if the losses are \kapparatioMzeroOno--\kapparatioMzeroHos{} times larger than our estimate of convection and radiation ($h\approx\himpliedMzeroOno$--\himpliedMzeroHos{} instead of $\approx11$~W\,m$^{-2}$\,K$^{-1}$). Evaporation and air flow through the ball, which we did not model and which have not been measured in defensive balls, would have to make up the difference. Unless they do, the model requires the bees to reduce their output.

In the single-temperature ball, holding the plateau against the losses costs $P=c\,m_b\,\kappa\,(T-\Tinf)\approx\PholdHos$ (\Am) and \PholdOno~mW (\Ac) per bee, between \Pholdmin{} and \Pholdmax~mW for radii of 3.4 to 2.0~cm. This uses the temperature at the sensor; the losses are set by the surface temperature, which the records do not give and which is lower if the surface is cooler than the centre, so these values are upper estimates. If all bees share the work, they would cut their output after the peak by a factor of about \heatholdratioOno--\heatholdratioHos{} (\cref{fig:ball}c). If only the bees around the hornet produced heat, a limiting case of what thermography of small balls shows (the hottest bees are there, but the outer bees also heat~\cite{Stabentheiner2007}), those bees would cut their output only about \rscutCoreHos-fold, and the centre records fit that scheme at least as well (\cref{app:schemes}). The size of the cut depends on where heat is produced, which the records do not show.

\subsection{A drifting thermostat reproduces the records}
A thermostat with a fixed set point captures the rise but not the plateau, which in both records declines slowly instead of staying flat (RMSE \rmseMoneHos{} and \rmseMoneOno~K; \cref{fig:ball}). Letting the set point fall removes this misfit: the RMSE drops to \rmseMtwoHos{} (\Am) and \rmseMthreeOno~K (\Ac), and the AIC drops by \dAICdriftHos{} and \dAICdriftOno{} (\cref{tab:fits}), or by \dAICeffDriftHos{} and \dAICeffDriftOno{} with the effective number of points. The fitted set point falls by \deltaminMtwoHos{} and \deltaminMthreeOno~K\,min$^{-1}$, that is by \driftTotHos{} and \driftTotOno~K between the maximum and the end of the heat-retaining phase. In the 10-min records of Sugahara \emph{et al.}~\cite{Sugahara2012} the mean temperature of \Ac{} balls also fell after the maximum, by 1.4--1.8~K, or about 0.3~K\,min$^{-1}$. This slow decline is what the numerical model with prescribed regulation missed~\cite{Shack2021}. The drifting thermostat also predicts data that it was not fitted to. Fitted only to the first \hoCut~min, the drifting thermostat predicts the remaining \hoNtestHos{} points of the \Am{} record with an RMSE of \hoRmseMtwoHos~K, whereas a fixed set point overshoots them by $\hoBiasMoneHos$~K on average (RMSE \hoRmseMoneHos~K; \cref{fig:holdout}). For the \Ac{} record the drift halves the prediction error (\hoRmseMthreeOno{} against \hoRmseMoneOno~K) but still overshoots by $\hoBiasMthreeOno$~K, because the record falls faster near its end than a linear drift fitted to its first \hoCut~min predicts. A constant rate of drift is therefore only an approximation. The drift is a description of the records, not a mechanism; possible causes are discussed in \cref{sec:discussion}.

The fitted gain is large compared with the loss rate, $\mu/\kappa=\muoverkappaMtwoHos$ and \muoverkappaMthreeOno: in the model, the bees correct a deviation that many times faster than the ball loses heat. The ball therefore follows the set point closely and settles only \droopHos{} and \droopOno~K below it, which is also why the fitted initial set points in \cref{tab:fits} lie above the observed maxima. The ceiling matters only in the \Am{} record. Without it the fit is only slightly worse (RMSE \rmseMthreeHos{} against \rmseMtwoHos~K; the AIC difference of \dAICceilHos{} falls to \dAICeffCeilHos{} with the effective number of points, too small to interpret), but the model then asks each bee for \PinitMthreeHos~mW at the onset, well above the \PwarmEsch--\PforagerStab~mW measured in warming, flying and foraging bees; with the ceiling, the most a bee produces is \PmaxMtwoHos~mW. We keep the ceiling for this physiological reason, not on statistical grounds. In the \Ac{} record the ceiling is never reached, and the closed form \eqref{eq:closed} suffices.

\begin{table}[t]\centering\small
\caption{Fits to the ball temperature ($\pm$ standard errors, which ignore autocorrelation and are optimistic). The AIC is given only as a descriptive guide (see Methods and \cref{app:aic}).}
\label{tab:fits}
\resizebox{\textwidth}{!}{%
\begin{tabular}{@{}lrrl@{}}\toprule
Model & RMSE (K) & AIC & Parameters\\\midrule
\multicolumn{4}{@{}l}{\emph{\Am{} $\times$ V.~simillima} (Hosono \emph{et al.}, Fig.~2A; $n=\nHos$)}\\
Fixed output, $\kappa$ free & \rmseMzeroHos & \aicMzeroHos & $\kappa$ = \kapparatioMzeroHos{} $\times$ physical\\
Thermostat, fixed set point & \rmseMoneHos & \aicMoneHos & $\Tref=\TrefMoneHos\degC$\\
Saturated thermostat, drifting set point & \rmseMtwoHos & \aicMtwoHos & $a=\aMtwoHos\pm\seaMtwoHos$~K\,s$^{-1}$, $\mu=\muMtwoHos\pm\semuMtwoHos$~s$^{-1}$, $T_{\text{ref},0}=\TrefMtwoHos\pm\seTrefMtwoHos\degC$, $\delta=\deltaminMtwoHos$~K\,min$^{-1}$\\
Linear thermostat, drift (closed form) & \rmseMthreeHos & \aicMthreeHos & $\mu=\muMthreeHos$~s$^{-1}$, $T_{\text{ref},0}=\TrefMthreeHos\degC$, $\delta=\deltaminMthreeHos$~K\,min$^{-1}$\\
Local thermostat in the conducting sphere & \rmseStwoHos & \aicStwoHos & $\mu=\muStwoHos$~s$^{-1}$, $T_{\text{ref},0}=\TrefStwoHos\degC$, $\delta=\deltaminStwoHos$~K\,min$^{-1}$\\\midrule
\multicolumn{4}{@{}l}{\emph{\Ac{} $\times$ V.~simillima} (Ono \emph{et al.}, Fig.~2; $n=\nOno$)}\\
Fixed output, $\kappa$ free & \rmseMzeroOno & \aicMzeroOno & $\kappa$ = \kapparatioMzeroOno{} $\times$ physical\\
Thermostat, fixed set point & \rmseMoneOno & \aicMoneOno & $\Tref=\TrefMoneOno\degC$\\
Linear thermostat, drift (closed form) & \rmseMthreeOno & \aicMthreeOno & $\mu=\muMthreeOno\pm\semuMthreeOno$~s$^{-1}$, $T_{\text{ref},0}=\TrefMthreeOno\pm\seTrefMthreeOno\degC$, $\delta=\deltaminMthreeOno$~K\,min$^{-1}$\\
Local thermostat in the conducting sphere & \rmseStwoOno & \aicStwoOno & $\mu=\muStwoOno$~s$^{-1}$, $T_{\text{ref},0}=\TrefStwoOno\degC$, $\delta=\deltaminStwoOno$~K\,min$^{-1}$\\\bottomrule
\end{tabular}}
\end{table}

\begin{figure}[t]\centering
\includegraphics[width=0.82\textwidth]{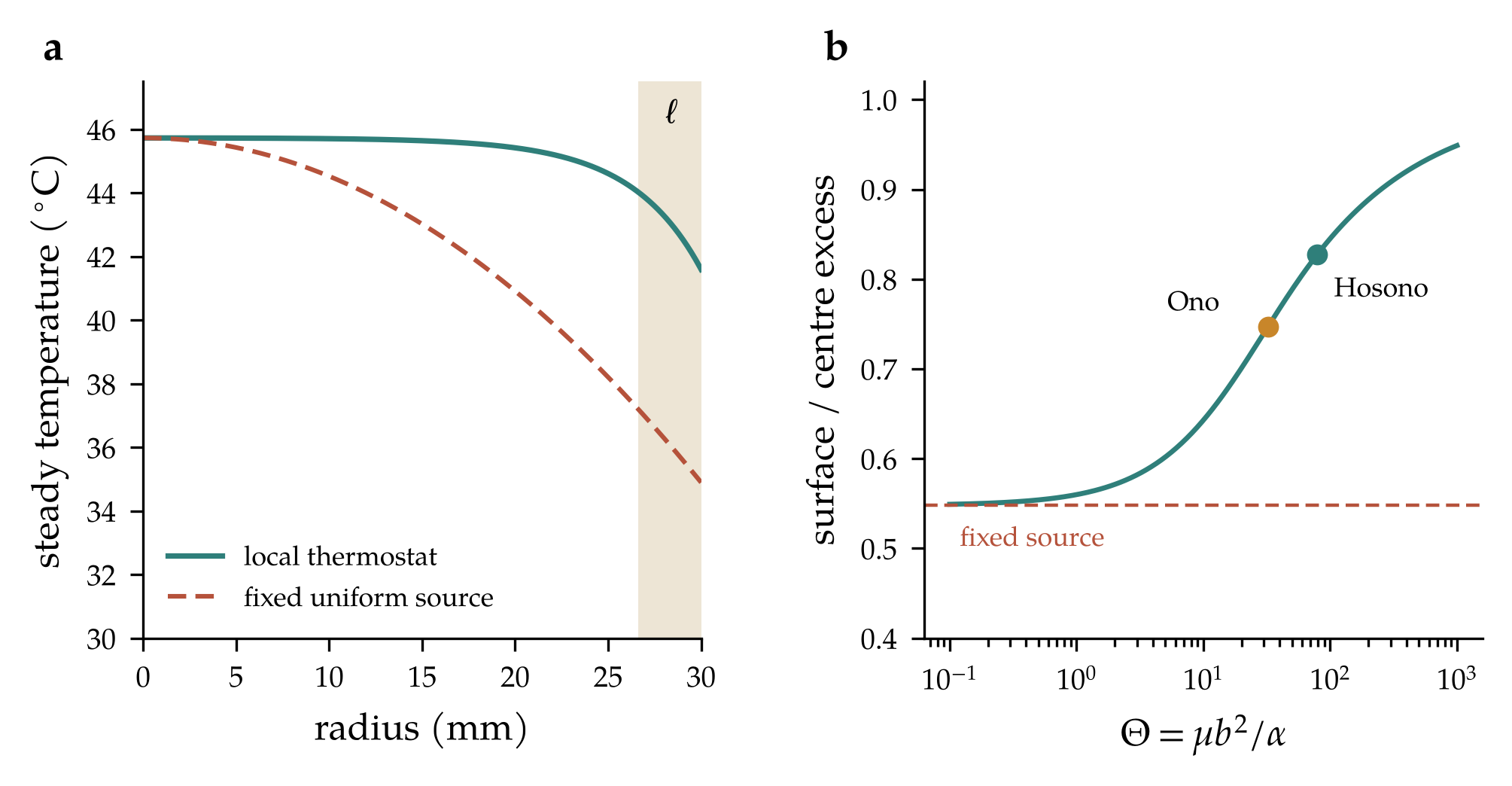}
\caption{\textbf{In the model, a local thermostat flattens the temperature inside the ball.} Model predictions. (a) Steady radial profiles in a ball of 3~cm radius with a local thermostat (gain fitted to the \Am{} record) and with a uniform fixed source giving the same centre temperature. Shaded: the boundary layer $\ell=\sqrt{k/\lambda}$. (b) Surface-to-centre ratio of the excess temperature as a function of $\Theta=\mu b^2/\alpha$, with the two fitted balls; dashed: fixed source.}
\label{fig:bl}
\end{figure}

The local thermostat of \cref{sec:local} fits as well as the single-temperature ball (RMSE \rmseStwoHos{} and \rmseStwoOno~K), and \eqref{eq:steady} shows why. The fitted gains give layers $\ell=\ellStwoHos$ and \ellStwoOno~mm thick, about the size of one bee and much thinner than the ball ($\Theta=\ThetaStwoHos$ and \ThetaStwoOno). The temperature in the model is therefore flat in the core and falls mostly in the outer few millimetres (\cref{fig:bl}): the surface is \dTcsStwoHos{} and \dTcsStwoOno~K cooler than the centre, against \dTcsFixHos{} and \dTcsFixOno~K for a fixed source with the same centre temperature (surface excess \ratioStwoHos{} and \ratioStwoOno{} of the centre excess, against \ratioUnreg). The ball is not isothermal, but local feedback alone makes it far more uniform than a fixed output can, and the single-temperature model fits the centre records as well as the conducting sphere. These profiles are predictions; recall that the records give only the temperature near the centre. Other spatial schemes, in which the core does the heating, fit the centre records as well or better, with very different profiles (\cref{app:schemes}).

When the plateau ends, the sensor cools with time constants of \taubreakHosBall--\taubreakOnoBall~min, three to five times faster than the model predicts for an intact ball that stops heating ($1/\kappa=\tauintact$~min). Within the model, the losses must rise, which is consistent with the ball opening up as the bees leave, the phase that Hosono \emph{et al.}\ call break-up~\cite{Hosono2017}. In the \Am{} record the temperature then rises once more, from about 38 to $41\degC$, before the final fall (\cref{fig:ball}a); the model does not describe this.

\subsection{Published contrasts are consistent with a set point}\label{sec:contrasts}
\begin{figure}[t]\centering
\includegraphics[width=\textwidth]{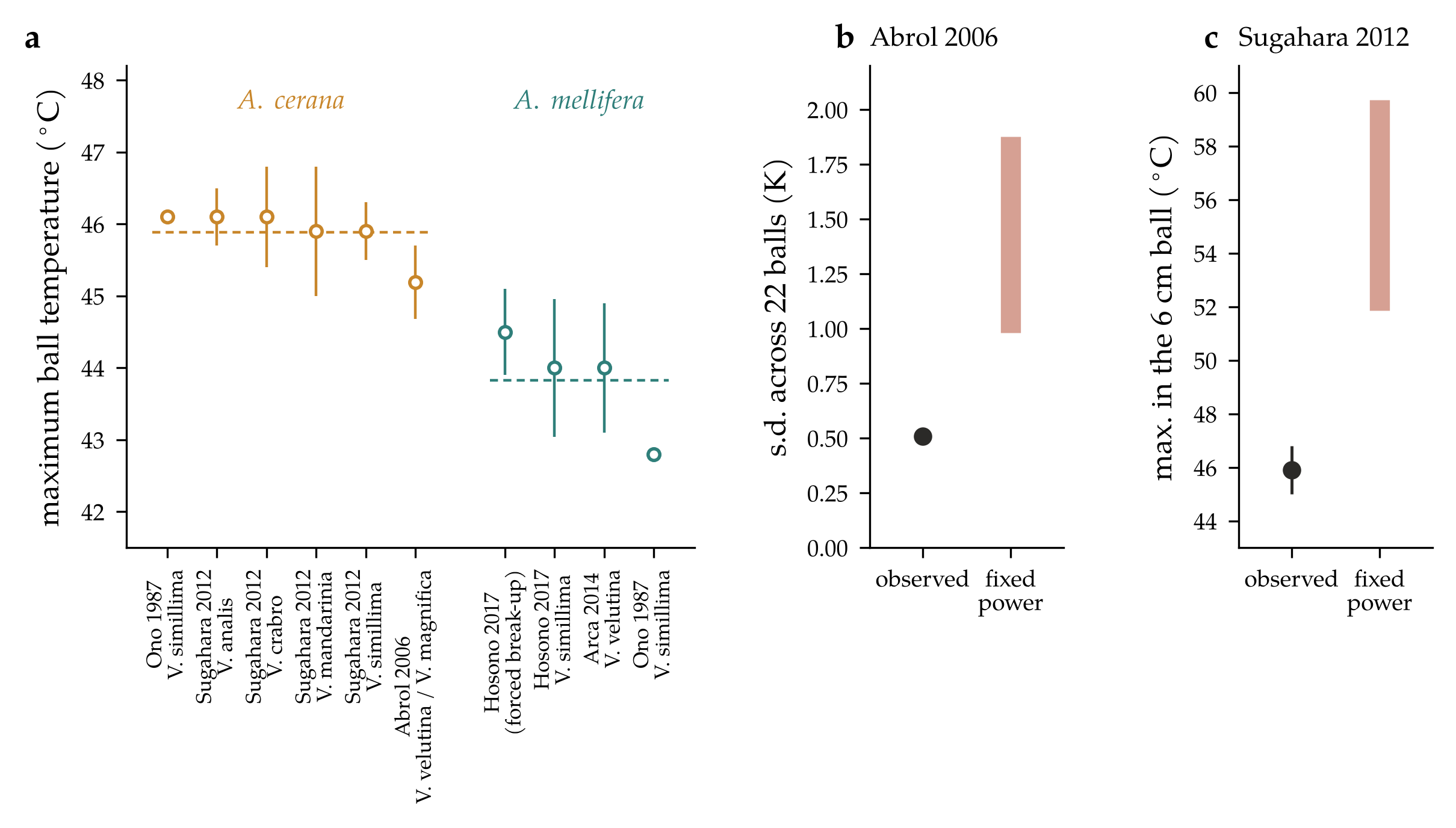}
\caption{\textbf{Published contrasts compared with a fixed output per bee.} (a) Maximum ball temperatures (mean $\pm$ s.d.) by bee species; dashed: group means. (b,c) What a fixed output per bee predicts (bars, range over the assumptions in the text) against what was observed.}
\label{fig:tests}
\end{figure}

The two rules make opposite predictions about ball size. Heat production grows with the volume of the ball and heat loss with its surface, so if every bee had a fixed output, larger balls would be hotter: in the single-temperature limit the steady excess is $g\,b/(3h)$, proportional to the radius and to $N^{1/3}$ for a ball of $N$ bees, and conduction adds a part proportional to $b^2$. A thermostat holds its set point whatever the size. Three published data sets test this (\cref{fig:tests}).

(i) Abrol~\cite{Abrol2006} measured 22 \Ac{} balls of 86--240 bees ($175.7\pm37.4$). With a fixed output, for mean excesses over the air of 15--20~K, this range of sizes alone would give a standard deviation of \abrolSDlo--\abrolSDhi~K between balls and a difference of \abrolRangeLo--\abrolRangeHi~K between the smallest and the largest. Abrol observed $45.19\pm0.51\degC$, a range of 1.8~K and no correlation with ball size ($r=0.22$).

(ii) Sugahara \emph{et al.}~\cite{Sugahara2012} found the same maximum, $45.9\degC$, in balls 4.5~cm across around \emph{V.~simillima} and 6~cm across around \emph{V.~mandarinia}. Scaling the excess of the smaller balls by the ratio of sizes, a fixed output would give \sugPredLo--\sugPredLumpedHi$\degC$ in the larger ones for air at 20--28$\degC$, and up to \sugPredHi$\degC$ with conduction.

(iii) Across five studies the maxima group by bee species, not by hornet species, country or ball size: \Ac{} \ceranaMean$\degC$ (\ceranaMin--\ceranaMax), \Am{} \melliferaMean$\degC$ (\melliferaMin--\melliferaMax; \cref{tab:plateaus}).

Tan \emph{et al.}~\cite{Tan2005}, who recorded balls for only 5~min and are therefore not in \cref{tab:plateaus}, found the same order between the species around \emph{V.~velutina}: $45.6\degC$ in \Ac{} and $44.3\degC$ in \Am{}, in balls of only about 32 and 23 workers. A set point that differs between the bee species would be consistent with all three observations. Other explanations cannot be excluded: the studies may differ in methods, sensor placement and air temperature, the ambient temperature of Abrol's balls is not reported, and with 22 balls a weak dependence on size could go undetected.

\begin{table}[t]\centering\small
\caption{Maximum temperature inside defensive balls. Not included: Ono \emph{et al.}\ 1995~\cite{Ono1995}, about $47\degC$ in \Ac{} balls around \emph{V.~mandarinia}, measured by thermography, and Tan \emph{et al.}\ 2005~\cite{Tan2005}, whose records last 5~min.}
\label{tab:plateaus}
\resizebox{\textwidth}{!}{%
\begin{tabular}{@{}lllrl@{}}\toprule
Study & Bee & Hornet & $n$ & $T_{\max}$ ($^\circ$C)\\\midrule
Ono \emph{et al.} 1987 \cite{Ono1987} & \Ac & \emph{V.~simillima} & 20 & 46.1 [45.2--47.0]; 180--300 bees\\
Sugahara \emph{et al.} 2012 \cite{Sugahara2012} & \Ac & \emph{V.~mandarinia} & 15 & $45.9\pm0.9$; ball 6~cm\\
 & \Ac & \emph{V.~analis} & 4 & $46.1\pm0.4$\\
 & \Ac & \emph{V.~simillima} & 4 & $45.9\pm0.4$; ball 4.5~cm\\
 & \Ac & \emph{V.~crabro} & 5 & $46.1\pm0.7$\\
Abrol 2006 \cite{Abrol2006} & \Ac & \emph{V.~velutina}, \emph{V.~magnifica} & 22 & $45.19\pm0.51$ [45.0--46.8]; 86--240 bees\\
Ono \emph{et al.} 1987 \cite{Ono1987} & \Am & \emph{V.~simillima} & -- & 42.8\\
Hosono \emph{et al.} 2017 \cite{Hosono2017} & \Am & \emph{V.~simillima} & 4 & $44.0\pm0.96$; forced break-up $44.5\pm0.6$\\
Arca \emph{et al.} 2014 \cite{Arca2014} & \Am & \emph{V.~velutina} & 55 & $44.0\pm0.9$ [colony means 42.8--44.4]; probe on the hornet's thorax\\\bottomrule
\end{tabular}}
\end{table}

\subsection{The hornet's thorax exceeds its measured surroundings}
\begin{figure}[t]\centering
\includegraphics[width=\textwidth]{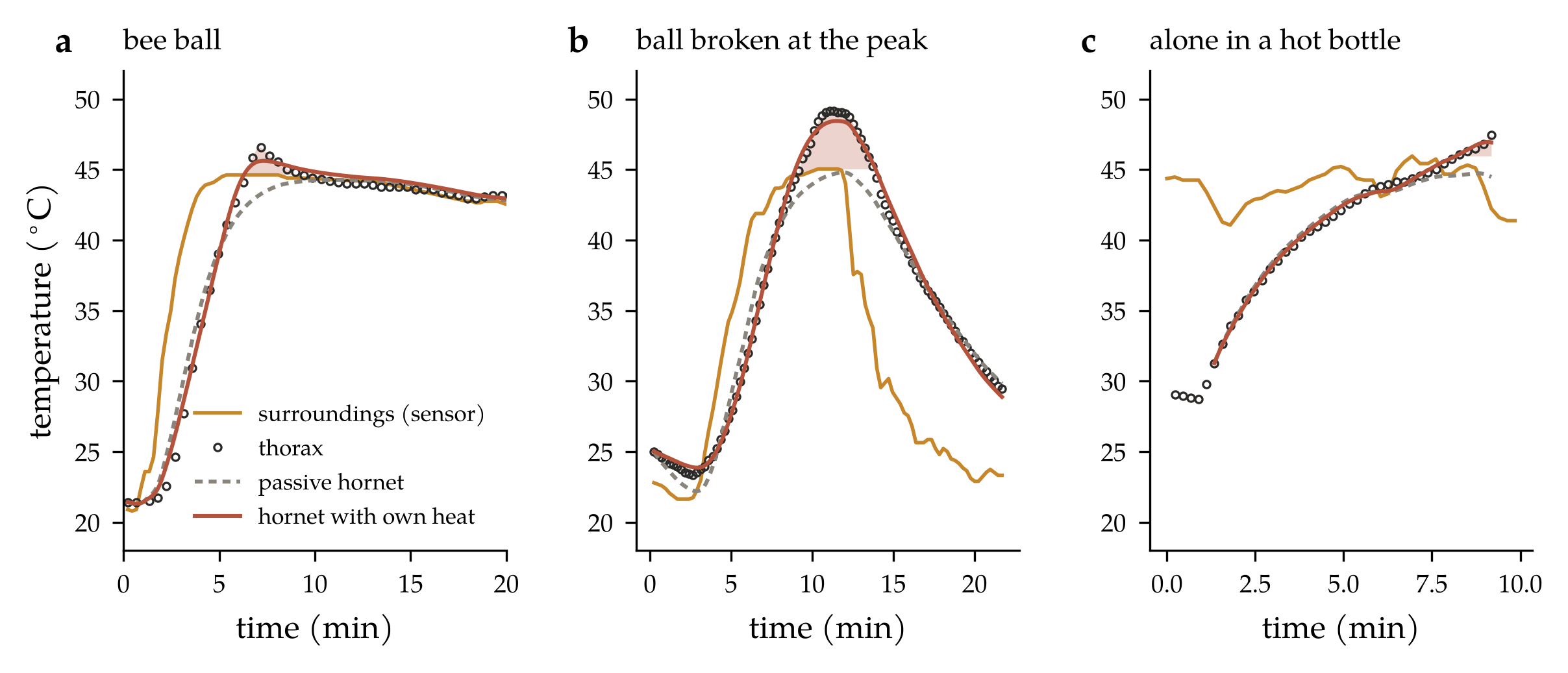}
\caption{\textbf{The hornet's thorax exceeds its measured surroundings.} Thorax temperature (circles) and the temperature measured around it (orange) in (a) a natural ball, (b) a ball broken by force at the hornet's peak and (c) a hornet alone in a bottle at $\approx45\degC$~\cite{Hosono2017}. Shaded: thorax above the running maximum of the measured surroundings, which a passive body cannot reach unless something it touches is hotter than the sensor. Lines: lumped hornet without (grey) and with (red) a burst of own heat.}
\label{fig:hornet}
\end{figure}

In all three experiments of Hosono \emph{et al.}\ the thorax becomes hotter than the running maximum of the temperature measured around it (\cref{fig:hornet}): by \excessA~K in the ball, \excessB~K when the ball is broken at the peak and \excessC~K alone in the hot bottle, above the digitisation error (median \digMedBall--\digMedThorax~K). Over four balls, Hosono \emph{et al.}\ also report a thorax that is on average hotter than the ball, and in the bottle maxima of $47.9\pm0.3\degC$ in the thorax against $44.4\pm1.7\degC$ in the air~\cite{Hosono2017}. In the model, a passive hornet cannot do this, provided the measured temperature is the hottest the hornet touches. This premise is not guaranteed: in the ball the side sensor records a single point, and the bees pressed against the hornet heat their own thoraces and can be hotter: in \Am{} balls around wasps, the bees clinging to the wasp reached $46.5\degC$, while the wasps stayed cooler than these bees~\cite{Stabentheiner2007}; in the bottle, however, there are no bees, and one sensor was in the thorax and the other in the air~\cite{Hosono2017}: the thorax was hotter than its surroundings, so the hornet produced heat of its own.

A hornet with a burst of own heat fits the three records (RMSE \rmseAbur, \rmseBbur{} and \rmseCburfix~K against \rmseApas, \rmseBpas{} and \rmseCpas~K for a passive body; the AIC differences, \dAIChornetA, \dAIChornetB{} and \dAIChornetC, are descriptive only, as for the ball). The case for the hornet's own heat rests on the model-free test above, not on these fits. The bursts carry \energyHornetMin--\energyHornetMax~K of the hornet's own heat capacity and peak at \pspecHornetMin--\pspecHornetMax~W per kg of hornet, below the specific power of a honeybee warming up or flying, $P_{\text{warm}}/m_b$ to $P_{\text{fly}}/m_b$ (\pspecWarmEsch--\pspecFlightEsch~W\,kg$^{-1}$)~\cite{Esch1960}. In the two balls the burst is centred on the rise of the thorax, at about \TthoraxTpA{} and \TthoraxTpB$\degC$; in the bottle its centre falls at the end of the record and is poorly constrained. The hornet's time constant is \tauHornetMin--\tauHornetMax~min in all conditions. Coupling the ball model to the hornet reproduces both sensors of the natural ball at once (RMSE \jrmseballfree{} and \jrmsethoraxfree~K), and a burst whose amplitude and width are taken from the other two experiments still gives \jrmsethoraxcal~K on the thorax (\cref{fig:S3}).

What produces this heat is open. Yellowjackets (\emph{Vespula}) that lose coordination at their critical thermal maximum, $\mathrm{CT}_{\max}=\CTmaxActKafer$--$\CTmaxKafer\degC$, then heat the thorax with their flight muscles, on average \boutKafer~K and at most \boutKaferMax~K above the abdomen, which the authors ascribe to a loss of nervous control of these muscles~\cite{Stabentheiner2012,Kaefer2012}. The excesses found here are of the same order, but in the two balls the burst is centred while the thorax is still below that temperature, so the heat may also come from the hornet's attempts to escape, as Hosono \emph{et al.}\ suggested~\cite{Hosono2017}. The records cannot separate the two, and neither has been measured in \emph{Vespa}.

\section{Discussion}\label{sec:discussion}
Our results suggest that the defensive ball behaves more like a thermostat than a furnace. Within the model, the bees can produce several times the heat needed to hold the plateau and reduce their output after the peak, and the maxima reported in the literature vary little with ball size but differ between bee species. This suggests an answer to the question of Sugahara \emph{et al.}~\cite{Sugahara2012}: about $46\degC$ in \Ac{} and $44\degC$ in \Am{} are more likely set points than capacity limits. The suggestion rests on our estimate of the heat losses; measurements of the bees' heat production would test it. A proportional controller, the simplest law with this property, describes the records with four or five parameters, each with a direct interpretation in the model: the ceiling as a per-bee power, the gain as a response time, the set point and its drift.

Two observations indicate how such feedback could arise. Flying \Am{} have been reported to reduce metabolic heat production as air temperature rises~\cite{Roberts1998}, and in \Ac{} heat alone activates the same brain regions as balling~\cite{Ugajin2012}. A bee that lowered its output above a threshold would act as a local thermostat. Within the model, such local feedback is enough to flatten the temperature in the core of the ball, with most of the drop in an outer layer a few millimetres thick and no transport of heat across the ball.

\emph{The radial profile: model and observation.} The flat core and the outer layer are predictions of the model, which the records, taken near the centre, cannot check. The only comparison between the core and the outer bees that we found is infrared thermography of small \Am{} balls around wasps and robber bees~\cite{Stabentheiner2007}: the bees clinging to the attacked insect were on average \coreOuterMin--\coreOuterMax~K warmer than the bees around them, and the authors concluded that intense heat production occurs only in the core, the outer bees, which also heat themselves (up to $43.9\degC$), acting as an insulating layer. In the model, a local thermostat with a single set point does the opposite: it puts almost all of the output in the outer layer, where heat is lost. Fitted to the centre records, schemes that put the heat in the core, with the outer bees aiming lower or not heating at all, fit at least as well as the local thermostat; their lower AIC does not survive the correction for autocorrelated residuals (\cref{app:schemes}). The records are therefore consistent with the thermography, but they cannot determine the scheme. The surface temperature helps: 15~min into the \Am{} record the four schemes put it between \rsTsurfMinHos{} and \rsTsurfMaxHos$\degC$, \rsdTMinHos--\rsdTMaxHos~K below the centre. Hosono \emph{et al.}\ published thermographs of their balls~\cite{Hosono2017}. Reading their colours against the scale printed on each image, we obtain a mean surface temperature of about $37\degC$ at the peak and $36\degC$ in the heat-retaining phase (35--$38\degC$, depending on where the edge of the ball is drawn). This is about 10~K above the surface of the core scheme and between those of the central and the local schemes, so heating by the core alone is unlikely. At $36\degC$ the exposed surface would also lose about a third less heat than the single-temperature model assumes. The comparison is approximate, because the air temperature and the trial of these images are not reported. Probes at several depths would give the whole profile.

The drift of the set point describes the records; it is not a mechanism, and we found no study that tested its cause. Several explanations are possible. The bees may leave the ball: Abrol reports that after 25--30~min only 30--40\% of the bees remain~\cite{Abrol2006}, although Ono \emph{et al.}\ found their number usually constant for more than 30~min~\cite{Ono1987}. They may tire or limit a costly effort: participation in a hot ball shortens the life of \Ac{} workers~\cite{Yamaguchi2018}. Or the stimulus may weaken as the hornet dies: balls around dummy wasps are cooler than balls around live ones~\cite{Tan2005}. The model cannot separate these, because a falling set point, a decreasing number of heaters and rising losses lower the temperature in the same way; counting the bees during the plateau, or comparing live and dummy hornets, would help. We also asked whether the decline could arise without any slow change, from a simple switch in behaviour: every bee heats at a fixed high rate until the temperature where it sits reaches a threshold, then switches for good to a fixed, lower rate. This rule fitted both records less well than the drifting thermostat (RMSE \tmRmseWHos{} and \tmRmseWOno~K when the whole ball switches at once, against \rmseMtwoHos{} and \rmseMthreeOno~K; \cref{app:twomode}). When each bee switches according to its own temperature, a thin outer layer never reaches the threshold and keeps the centre close to it, so the temperature at the centre hardly declines. A candidate mechanism that does reproduce the drift combines two properties of individual bees: they stop heating at different temperatures, and each can heat only for a limited time. The bees that aim highest are then the ones that heat, and therefore the ones that tire, so the set point of the ball as a whole falls. Fitted to the \Am{} record, this reproduces it about as well as the drifting thermostat (\cref{app:onoff}). It is a sufficient mechanism, not a demonstrated one: a temperature record cannot tell it from a gradual change in every bee.

The species difference may matter for the hornet. In humid, CO$_2$-rich air the lethal temperature of \emph{V.~mandarinia} falls to about $44\degC$, below the maxima of \Ac{} balls, while the lethal temperature of the bees is about $50\degC$~\cite{Sugahara2012}. The lower maxima of \Am{} balls can still be lethal: all the \emph{V.~simillima} in the experiments of Hosono \emph{et al.}\ were dead when balling ended~\cite{Hosono2017}. Whether they are less lethal than \Ac{} balls was not examined here.

\emph{A correction for future models.} The only previous model of the defensive ball~\cite{Shack2021} gave the bees a specific heat of $1422.5$~J\,kg$^{-1}$\,K$^{-1}$. That number is the mean of the heat capacities that Basak \emph{et al.}\ list for four swarms~\cite{Basak1996}, which are in kJ\,m$^{-3}$\,K$^{-1}$: heat capacities per cubic metre of swarm, not per kilogram of bee. Dividing each by its swarm's density gives the specific heat of insect tissue, \ctissue~J\,kg$^{-1}$\,K$^{-1}$ (\cref{app:params}). Multiplied by a bulk density, the misread value makes $\rho c$ \rhocratio{} times too small, and per-bee powers derived from fitted heating rates too small by the same factor. With the corrected value the powers of the heating phase are of the same order as those measured in warming and foraging bees.

\emph{Limitations.} The most important limitation, already mentioned, is the single sensor near the centre of each ball: as far as we know, the temperature inside a defensive ball away from the centre has never been measured, and the published thermographs of the surface~\cite{Hosono2017} may not show the ball of our record. Hence (i) the radial profiles of \cref{fig:bl,fig:S4} are model predictions; (ii) whether the interior is nearly uniform, as the single-temperature model assumes, cannot be tested; (iii) the heat lost, and with it the power needed to hold the plateau and the cut after the peak, depend on the surface temperature, which the records do not give, and on where heat is produced (\cref{app:schemes}); and (iv) the distance of the sensor from the centre is uncertain (moving it by 5~mm in the model changes the fits little; \cref{app:schemes}). Second, the two ball records are single trials; the summary statistics of the same and other studies (\cref{tab:plateaus}) serve as checks. Third, the size of the balls was not measured: we assumed a radius of \bball~cm for the \Am{} ball and tested 2.0--3.4~cm. The radius changes the power needed to hold the plateau, which varies as $1/b$ (\Pholdmax{} to \Pholdmin~mW per bee over that range), but hardly the heating power, which is set by the slope of the record (\PminHosRhi{} to \PminHosRlo~mW). The balls also rest on the hive, and our equations hold for a half sphere only if its base loses no heat: for 250 bees, a base that lost as much heat as the rest of the surface would raise the power that holds the plateau from about 6 to 9~mW per bee and reduce the cut after the peak to about 6--7-fold. The model also treats the ball as a closed group, although bees move inside it and some leave during the plateau~\cite{Hosono2017}. Bees that arrive cool must be warmed: replacing 10\% of the bees per minute would cost up to about 11~mW per bee, more than the power that holds the plateau, and would make the cut after the peak smaller, although only a replacement of about 40--50\% per minute would remove it. We found no measurement of this exchange. Fourth, the physical parameters are estimates: $k$ was estimated from dead bees, $h$ is calculated for a sphere rather than measured, the mass of 0.1~g per bee is a value for \Am{}, and \Ac{} workers are lighter, which lowers their power per bee in proportion, and humidity, CO$_2$, evaporation and air flow through the ball are not modelled. Fifth, the residuals are autocorrelated, so we use the AIC only descriptively; the hold-out test rests on two single records and three cut times. Finally, the hornet is a single lumped body, and the test of its own heat assumes that the measured surroundings are the hottest thing the hornet touches; in the balls, the temperatures of the bees in contact with it are not reported.

\emph{Predictions.} In the model, a thermostat predicts that the plateau changes little with ambient temperature, while the heat needed to hold it does ($\propto T-\Tinf$); a fixed output predicts the opposite. Records of balls at different ambient temperatures, with the number of bees counted, would distinguish the two and would help to separate the possible causes of the drift.

\emph{Future work.} Three steps follow directly from the model. First, the ball could also carry a balance of carbon dioxide. For a given metabolic fuel, the CO$_2$ that bees release is proportional to the heat they produce, so the heat production fitted here would set the source of CO$_2$, and the ball would lose CO$_2$ by exchange with the air at its surface, as it loses heat. Such a balance would predict how the CO$_2$ concentration in the ball changes with time, which could be compared with measurements inside balls~\cite{Sugahara2009}, and, together with the temperature, when the hornet dies, since high CO$_2$ and humidity lower its lethal temperature~\cite{Sugahara2009,Sugahara2012}. Second, the temperature should be measured at several depths in the same ball, for example at the centre, at half the radius and just below the surface. This would test the flat core and thin outer layer that the local thermostat predicts (\cref{sec:local}) and show which spatial scheme holds (\cref{app:schemes}). Third, video of balls from formation to dispersal could test what a single sensor cannot. Infrared images, such as those that Hosono \emph{et al.}\ took every minute~\cite{Hosono2017}, give the temperature of the surface, which in the model sets the heat lost, although thermography sees only the outer bees~\cite{Stabentheiner2007}. Ordinary video would give the size and shape of the ball, which we had to assume, and the flow of bees, that is, how many join and leave it per minute. This is not the same as the number present, because arrivals can balance departures. The flow matters for two reasons: bees that arrive cool must be warmed, which raises the power needed to hold the plateau, and the mechanism of \cref{app:onoff} assumes that bees that leave are not replaced. Marked bees would show whether the same individuals return, and infrared images would give the temperature at which they arrive.

\section*{Ethics}
This work uses only data from published studies; no animals were used.

\section*{Data accessibility}
Digitised data, code, the scripts that produce every figure and every number in the text, and a complete derivation are available at \url{https://github.com/G-Vian/beeball-thermostat-code}. The appendices describe the treatment of autocorrelated residuals (\cref{app:aic}), the hold-out prediction test (\cref{app:holdout}), a test of a two-mode heating rule (\cref{app:twomode}) and a candidate mechanism for the drift (\cref{app:onoff}).

\section*{Declaration of AI use}
During the preparation of this work, we used an AI tool, Claude, to assist with literature searching, code refining and debugging, organising the code repository, checking the claims and calculations of the manuscript against the sources and the model, and checking the grammar and syntax of the manuscript. We reviewed and verified all content and take full responsibility for the publication.

\section*{Competing interests}
We declare we have no competing interests.

\section*{Funding}
This work was supported by the Coordena\c{c}\~ao de Aperfei\c{c}oamento de Pessoal de N\'ivel Superior - Brasil (CAPES), grant number 88887.142306/2025-00.

\appendix
\renewcommand{\thesection}{\Alph{section}}
\section{The conducting ball: series solution}\label{app:series}
We follow \"Ozi\c{s}ik~\cite{Ozisik1968}: the sphere is reduced to a slab by the substitution $U=r\theta$ and solved by a finite integral transform.

\subsection{Heat equation and boundary condition}\label{der:pde}
Conservation of energy in the shell between $r$ and $r+\Delta r$, with the conductive flux $q_r=-k\,\partial_rT$ (Fourier's law), gives $\rho c\,\partial_tT=-r^{-2}\partial_r(r^2q_r)+g$ as $\Delta r\to0$, which is \eqref{eq:pde} for $\theta=T-\Tinf$. At the surface the conducted flux is removed by the air at the rate $h\,\theta(b,t)$ (Newton's law of cooling). The excess temperature is bounded at the centre and zero when the ball forms. In $\theta$ the boundary condition is homogeneous; in $T$ it would carry the datum $h\Tinf$.

\subsection{Eigenvalues, norm and kernel}\label{der:norm}
With $U=r\theta$, \eqref{eq:pde} becomes a slab held at zero on one face with a convective condition on the other:
\begin{equation}
\partial_tU=\alpha\,\partial_r^2U+\frac{r\,g}{\rho c},\qquad U(0,t)=0,\qquad \partial_rU+HU=0\ \text{at}\ r=b,\qquad H=\frac{\mathrm{Bi}-1}{b}.
\label{der:U}
\end{equation}
Separation of variables gives $\psi''+\beta^2\psi=0$ with $\psi(0)=0$ and $\psi'(b)+H\psi(b)=0$, so $\psi_m=\sin\beta_mr$ and, with $x=\beta b$,
\begin{equation}
x\cot x=1-\mathrm{Bi}.
\label{der:eigeq}
\end{equation}
Because $x\cot x$ decreases strictly between its poles and $1-\mathrm{Bi}<1$, \eqref{der:eigeq} has exactly one root $x_m$ in each interval $((m-1)\pi,m\pi)$, with $x_m=(m-\frac12)\pi+(\mathrm{Bi}-1)/[(m-\frac12)\pi]+O(m^{-3})$, and all eigenvalues are positive. The eigenfunctions of the sphere, $X_m=\sin(\beta_mr)/r$ with $X_m(0)=\beta_m$, are orthogonal with weight $r^2$, because $\psi_m$ and $\psi_n$ satisfy the same boundary conditions. Their norm, the normalised kernel of the transform and the projection of a constant are
\begin{equation}
\begin{gathered}
N_m=\frac b2-\frac{\sin2\beta_mb}{4\beta_m}=\frac{b(\beta_m^2+H^2)+H}{2(\beta_m^2+H^2)},\\
K_m(r)=\frac{\sin\beta_mr}{\sqrt{N_m}}=\sqrt2\Big[\frac{\beta_m^2+H^2}{b(\beta_m^2+H^2)+H}\Big]^{1/2}\sin\beta_mr,\\
\Phi_m=\int_0^bX_mr^2\,\dd r=\frac{\sin\beta_mb-\beta_mb\cos\beta_mb}{\beta_m^2}=\frac{\mathrm{Bi}\,\sin\beta_mb}{\beta_m^2},\\
C_m=\frac{\Phi_m}{N_m},\qquad 1=\sum_mC_mX_m(r)\quad(0\le r<b).
\end{gathered}
\label{der:normeq}
\end{equation}
The two forms of $N_m$ agree because \eqref{der:eigeq} gives $\tan\beta_mb=-\beta_m/H$, and the last form of $\Phi_m$ uses the same root condition.

\subsection{Solution for any source}\label{der:transform}
Define $\bar\theta_m(t)=\int_0^b\theta X_mr^2\,\dd r=\int_0^bU\psi_m\,\dd r$, so that $\theta=\sum_mX_m\bar\theta_m/N_m$. Multiply \eqref{der:U} by $\psi_m$ and integrate over $[0,b]$. Green's identity, $\int_0^b(\psi_m\partial_r^2U-U\psi_m'')\,\dd r=[\psi_m\partial_rU-U\psi_m']_0^b=0$, removes the boundary terms, because $U$ and $\psi_m$ vanish at the centre and satisfy the same condition at $r=b$. With $\bar g_m=\int_0^bgX_mr^2\,\dd r$ and $\bar\theta_m(0)=0$,
\begin{equation}
\frac{\dd\bar\theta_m}{\dd t}=-\alpha\beta_m^2\bar\theta_m+\frac{\bar g_m}{\rho c}
\quad\Longrightarrow\quad
\bar\theta_m(t)=\frac1{\rho c}\int_0^t\e^{-\alpha\beta_m^2(t-u)}\bar g_m(u)\,\dd u,
\label{der:mode}
\end{equation}
which gives \eqref{eq:series}. In the absolute temperature the boundary term would be $\psi_m(b)\,bh\Tinf/k$ instead of zero.

\subsection{Uniform source, steady state and convergence}\label{der:uniform}
\begin{figure}[h]\centering
\includegraphics[width=0.48\textwidth]{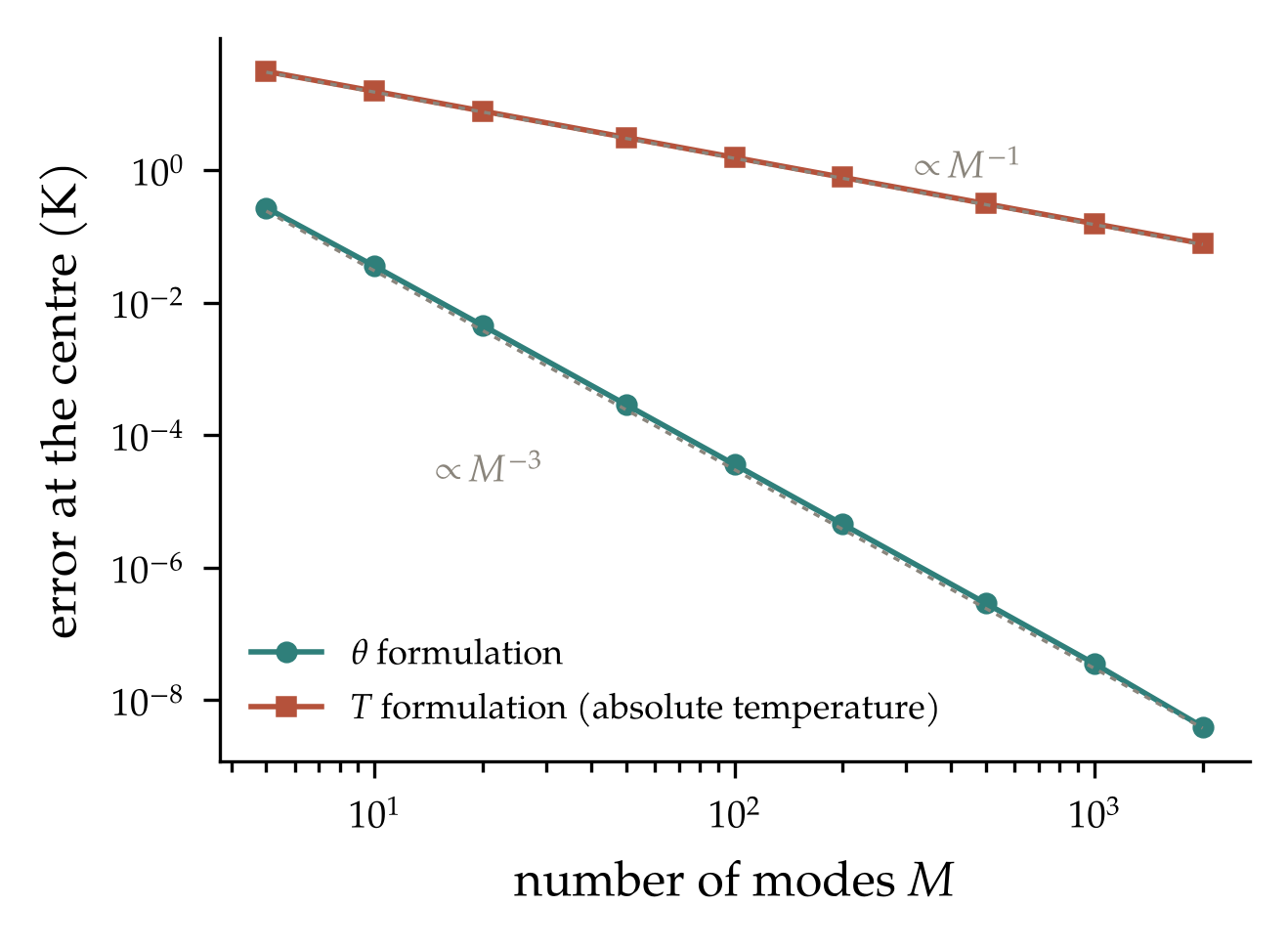}
\caption{Truncation error of the series at the centre ($t=600$~s), with the series written for the excess temperature $\theta=T-\Tinf$ (circles) and for the absolute temperature in kelvin (squares).}\label{fig:S1}
\end{figure}

For a uniform source $g_0$ switched on at $t_0$, $\bar g_m=g_0\Phi_m$ and
\begin{equation}
\begin{gathered}
\theta(r,t)=\frac{g_0}{k}\sum_mC_mX_m(r)\,\frac{1-\e^{-\alpha\beta_m^2t'}}{\beta_m^2}\ \longrightarrow\ \theta_{\text{ss}}(r)=\frac{g_0(b^2-r^2)}{6k}+\frac{g_0b}{3h},\\
\frac{\theta_{\text{ss}}(b)}{\theta_{\text{ss}}(0)}=\frac{1}{1+\mathrm{Bi}/2}=\ratioUnreg.
\end{gathered}
\label{der:ss}
\end{equation}
The centre excess has a part $g_0b/(3h)\propto b$ from the surface and a part $g_0b^2/(6k)\propto b^2$ from conduction, the latter a fraction $\omega_c=(\mathrm{Bi}/2)/(1+\mathrm{Bi}/2)$ of the whole; the series reproduces the steady state to \num{\verifSteadyMax}~K. At the centre the terms of the series decay as $(g_0b^2/k)\,2\,\mathrm{Bi}\,(-1)^{m+1}/x_m^3$, so the truncation error after $M$ modes is about $(g_0b^2/k)\,\mathrm{Bi}/(\pi M)^3$. If the absolute temperature is expanded instead, the constant $\Tinf$ enters as $\Tinf\sum_mC_mX_m$, whose terms at the centre decay only as $1/m$: the error is then about $\mathrm{Bi}\,\Tinf/(\pi M)$, \errTFifty~K at $M=50$ against \num{\errThetaFifty}~K for $\theta$ (\cref{fig:S1}). A finite-volume solution (80 shells) agrees with the series to \verifFVmax~K.

\section{The single-temperature ball}\label{app:lumped}
\subsection{Energy balance and power per bee}\label{der:lumped}
Integrating \eqref{eq:pde} over the ball, the conduction term gives $4\pi k[r^2\partial_r\theta]_0^b=-4\pi b^2h\,\theta(b,t)$; dividing by the volume $\frac43\pi b^3$ gives \eqref{eq:balance} exactly, and replacing $\theta(b,t)$ and $\langle\theta\rangle$ by one temperature gives \eqref{eq:lumped}. With $n_b=\rho_{\text{bulk}}/m_b$ bees per unit volume and $\rho c=\rho_{\text{bulk}}c$, $P=g/n_b=c\,m_b\,g/\rho c$, which is \eqref{eq:Pbee}. In a steady state $g/\rho c=\kappa\theta$, so holding an excess $\theta$ costs $P_{\text{hold}}=c\,m_b\,\kappa\,\theta$ per bee, proportional to $1/b$.

\subsection{Closed forms}
\emph{Fixed output.} With $g/\rho c=a$, $T=\Tinf+(T_{\text{init}}-\Tinf)\e^{-\kappa t'}+(a/\kappa)(1-\e^{-\kappa t'})\to\Tinf+a/\kappa$, and the ball reaches a temperature $T_1<\Tinf+a/\kappa$ at
\begin{equation}
t'_1=-\frac1\kappa\ln\frac{a/\kappa-(T_1-\Tinf)}{a/\kappa-(T_{\text{init}}-\Tinf)}.
\label{der:t1}
\end{equation}

\emph{Proportional output with a drifting set point.} Below the ceiling, \eqref{eq:lumped} with \eqref{eq:thermostat} reads $\dot T=-sT+sT^*-\mu\delta t'$, and the integrating factor $\e^{st'}$ gives \eqref{eq:closed}. Without drift $T\to T^*$, below the set point by the droop $\kappa(\Tref-\Tinf)/(\mu+\kappa)$. With drift, for $st'\gg1$, $T\simeq T^*-(\mu\delta/s)t'+\mu\delta/s^2$: the ball cools at the rate $\mu\delta/s$, and the output stays positive as long as $\Tref-\Tinf>\mu\delta/(\kappa s)$.

\emph{Saturated output.} While $\mu(\Tref-T)>a$ the ball follows the fixed-output solution. It leaves the ceiling at $T_{\text{sw}}=\Tref-a/\mu$, at the time $t'_{\text{sw}}$ given by \eqref{der:t1} with $T_1=T_{\text{sw}}$; with drift the switch solves $T_{\text{fixed}}(t')=\Tref(t')-a/\mu$, whose left side rises and right side falls, so there is at most one switch. From then on \eqref{eq:closed} applies, with time, temperature and set point taken at the switch; since $\dot T>-\mu\delta/s>-\delta$, $\Tref-T$ decreases, the output falls monotonically from $a$ and the ceiling is not reached again.

\emph{Stability.} A fixed point of $\dot T=g(T)/\rho c-\kappa(T-\Tinf)$ is stable if $g'(T^*)<\rho c\,\kappa$, which holds for any output that decreases with temperature. The closed forms agree with numerical integration to \num{\verifLumpedMax}~K.

\subsection{Energetics of the plateau and size scaling}
\emph{Initial power.} At the steepest slope of a record, $\dot T_{\max}$ (60-s running mean), \eqref{eq:lumped} gives $a\ge a_{\min}=\dot T_{\max}+\kappa(T_{\text{slope}}-\Tinf)$, where $T_{\text{slope}}$ is the temperature at that moment, and \eqref{eq:Pbee} gives $P\ge c\,m_ba_{\min}$: \PminHos{} and \PminOno~mW.

\emph{Unregulated counterfactual.} If the output $a_{\min}$ were kept constant, it would bring the single-temperature ball to $\Tinf+a_{\min}/\kappa$ (\excessLumpedHos{} and \excessLumpedOno~K above the air) and, by \eqref{der:ss}, the centre of a conducting ball to $\theta(0)=a_{\min}[b^2/(6\alpha)+1/\kappa]$, that is \excessSphereHos{} and \excessSphereOno~K above the air. By \eqref{der:t1}, the single-temperature ball would pass $50\degC$ after \tfiftyHos{} and \tfiftyOno~min.

\emph{Hold power and cut.} At the plateau temperature $T_p$ (median between 10 and 25~min), $P_{\text{hold}}=c\,m_b\,\kappa(T_p-\Tinf)$ is \PholdHos{} and \PholdOno~mW, and the cut $c\,m_ba_{\min}/P_{\text{hold}}$ is about \heatholdratioHos{} and \heatholdratioOno. These hold powers are upper estimates, because the loss is set by the surface temperature, which the records do not give and which lies below the centre temperature in every scheme of the model.

\emph{Size scaling of a fixed output.} With a fixed power per bee and the same packing, $g$ is the same in every ball. The steady excess of the single-temperature ball is then $gb/(3h)\propto b$, and at the centre of a conducting ball it is $\bar\theta[(1-\omega_c)\xi+\omega_c\xi^2]$, with $\xi=b/\bar b=(N/\bar N)^{1/3}$ relative to a reference ball of centre excess $\bar\theta$. For Abrol's balls~\cite{Abrol2006}, $N$ was drawn from a normal distribution with mean 175.67 and standard deviation 37.35 truncated to 86--240 (200\,000 draws), with $\bar\theta=15$--20~K. For a small coefficient of variation the spread between balls is about $\frac13\mathrm{SD}(N)/\bar N\approx0.07$ of $\bar\theta$ (\abrolSDlo~K in the Monte Carlo for $\bar\theta=15$~K, after truncation). For Sugahara's balls~\cite{Sugahara2012} the diameter ratio is $6/4.5=4/3$, and a fixed output would carry the larger ball to $\Tinf+(45.9-\Tinf)\times\frac43$ (single temperature) or $\Tinf+(45.9-\Tinf)[(1-\omega_c)\frac43+\omega_c\frac{16}9]$ (conducting), for air at 20--$28\degC$.

\section{The local thermostat}\label{app:spatial}
With $g=\lambda(\Tref-T)$, $\bar g_m=\lambda(\theta_{\text{ref}}\Phi_m-\bar\theta_m)$, and each mode obeys $\dot{\bar\theta}_m=-s_m\bar\theta_m+\mu\theta_{\text{ref}}(t)\Phi_m$ with $s_m=\alpha\beta_m^2+\mu$. For $\theta_{\text{ref}}=\theta_{\text{ref},0}-\delta t'$ the convolution gives
\begin{equation}
\theta(r,t)=\mu\sum_mC_mX_m(r)\Big\{\theta_{\text{ref},0}\frac{1-\e^{-s_mt'}}{s_m}-\delta\Big[\frac{t'}{s_m}-\frac{1-\e^{-s_mt'}}{s_m^2}\Big]\Big\}.
\end{equation}
In the steady state $\psi=\theta-\theta_{\text{ref}}$ solves $\nabla^2\psi=\zeta^2\psi$, whose solution regular at the centre is $A\sinh(\zeta r)/r$; the Robin condition fixes $A$ and gives \eqref{eq:steady}. With $x=\zeta b=\sqrt\Theta$,
\begin{equation}
\frac{\theta_{\text{ss}}(0)}{\theta_{\text{ref}}}=1-\frac{\mathrm{Bi}\,x}{x\cosh x-\sinh x+\mathrm{Bi}\sinh x},\qquad
\frac{\theta_{\text{ss}}(b)}{\theta_{\text{ref}}}=\frac{x\cosh x-\sinh x}{x\cosh x-\sinh x+\mathrm{Bi}\sinh x}.
\end{equation}
For small $x$ the surface excess is $1/(1+\mathrm{Bi}/2)$ of the centre excess, as for a fixed source; for large $x$, $\theta(0)\to\theta_{\text{ref}}$ and $\theta(b)/\theta_{\text{ref}}\simeq(x-1)/(x-1+\mathrm{Bi})$. The steady output, proportional to $\sinh(\zeta r)/r$, is $\sinh x/x$ times larger at the surface than at the centre.

\section{The hornet}\label{app:hornet}
The solution of $\dot T_V=(T_{\text{env}}-T_V)/\tau(t)+q$ is
\begin{equation*}
T_V(t)=w(t,0)\,T_V(0)+\int_0^tw(t,u)\Big[\frac{T_{\text{env}}(u)}{\tau(u)}+q(u)\Big]\dd u,\qquad w(t,u)=\exp\Big(-\int_u^t\frac{\dd v}{\tau(v)}\Big).
\end{equation*}
Since $\partial_uw(t,u)=w(t,u)/\tau(u)$, $w(t,0)+\int_0^tw(t,u)\tau(u)^{-1}\dd u=1$: for $q=0$ the temperature is a convex combination of $T_V(0)$ and past values of $T_{\text{env}}$, so it cannot exceed the highest of them. In the fits, $q(t)=A\exp[-(t-t_p)^2/(2\sigma^2)]$ is a Gaussian burst, which carries $A\sigma\sqrt{2\pi}$ kelvin of the hornet's heat capacity and peaks at the specific power $cA$; the time constant may change when the ball breaks up; the environment is the measured side-sensor temperature (or the bottle air); and, for the bottle, $\tau$ was fitted on the first 6.5~min and held fixed. Fitted time constants: \tauoneAbur~s (ball), \tauoneBbur~s (ball later broken), \tauoneCburfix~s (bottle).

\begin{figure}[h]\centering
\includegraphics[width=0.55\textwidth]{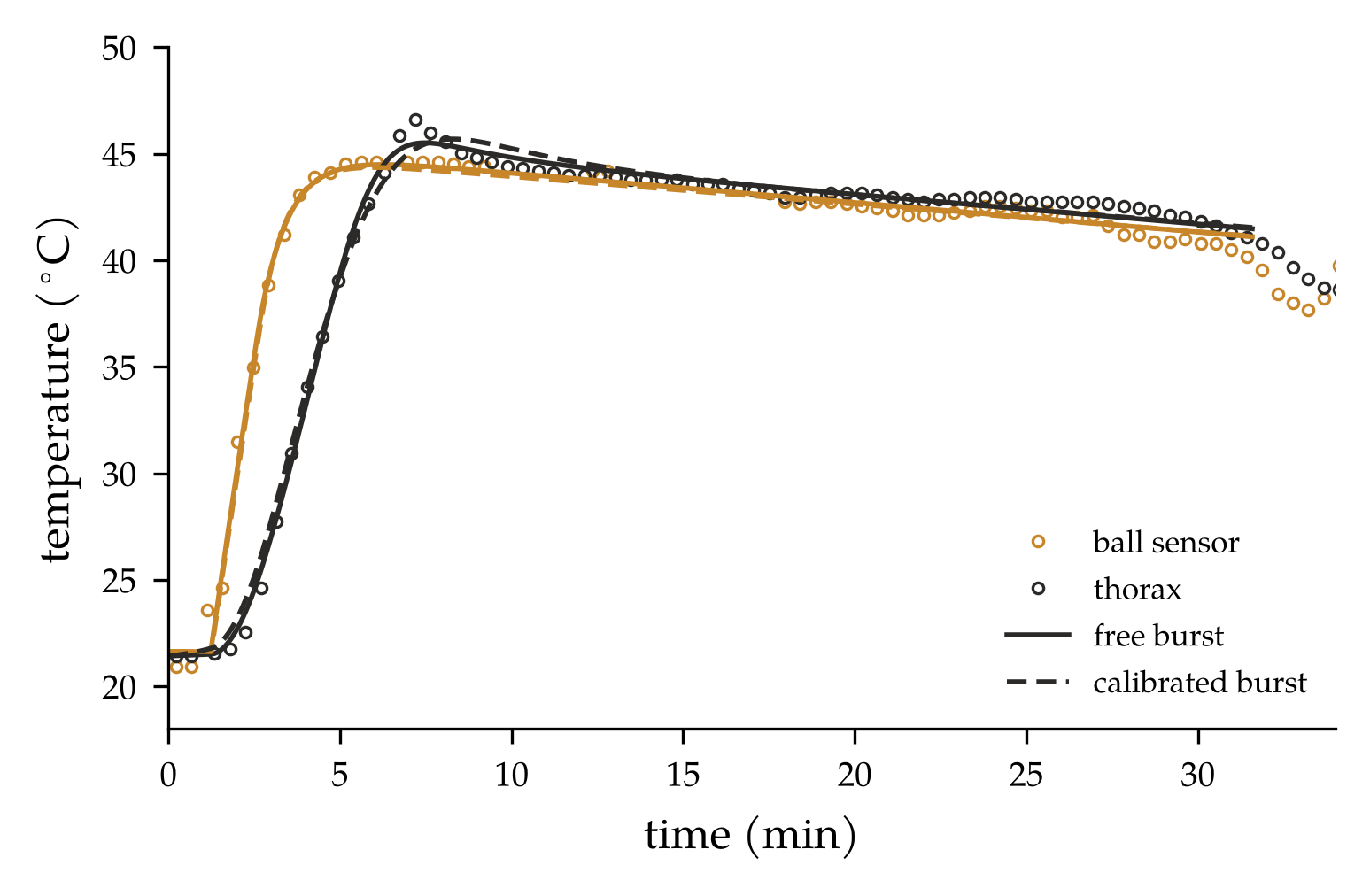}
\caption{Ball and hornet fitted together (natural ball): burst free (solid) or with amplitude and width from the other experiments (dashed).}
\label{fig:S3}
\end{figure}

\section{Parameters}\label{app:params}
\emph{Heat capacity.} Basak \emph{et al.}~\cite{Basak1996} (Table~3) list $C_s=1280$, 1850, 1110 and 1450~kJ\,m$^{-3}$\,K$^{-1}$ for swarms of density 383.3, 552.4, 332 and 434~kg\,m$^{-3}$. The quotients $C_s/\rho$, 3.339--3.349~kJ\,kg$^{-1}$\,K$^{-1}$, are the same for all four, as expected of a heat capacity per unit volume divided by a density: they give the specific heat of insect tissue~\cite{Heinrich1993}, $c=\ctissue$~J\,kg$^{-1}$\,K$^{-1}$. With $\rho_{\text{bulk}}=\rhobulk$~kg\,m$^{-3}$, within the range of these swarms, $\rho c=\rhoc\times10^6$~J\,m$^{-3}$\,K$^{-1}$, \rhocratio{} times the value obtained by reading the mean of $C_s$ as a specific heat.

\emph{Heat-transfer coefficient.} For natural convection from a sphere of diameter $D$~\cite{Churchill1983}, $\mathrm{Nu}=h_cD/k_{\text{air}}=2+0.589\,\mathrm{Ra}^{1/4}/[1+(0.469/\mathrm{Pr})^{9/16}]^{4/9}$, with $\mathrm{Ra}=g_{\text{grav}}\beta_{\text{air}}\Delta T\,D^3/(\nu_{\text{air}}\alpha_{\text{air}})$ and air properties at the film temperature. Linearised radiation adds $h_r=4\varepsilon\sigma_{\text{SB}}T_m^3$, with $T_m$ the mean of the surface and air temperatures in kelvin and $\varepsilon=0.95$. For $D=4.5$--6~cm, a surface at 32--$44\degC$ and air at $22\degC$, $\mathrm{Ra}=(\RaMin$--$\RaMax)\times10^5$, $h_c=\hconvMin$--$\hconvMax$, $h_r=\hradMin$--$\hradMax$ and $h=\htotMin$--$\htotMax$~W\,m$^{-2}$\,K$^{-1}$.

\emph{Derived quantities} ($b=\bball$~cm): $\alpha=\alphaball\times10^{-7}$~m$^2$\,s$^{-1}$, $\mathrm{Bi}=\Biot$, $\kappa=\kappaball\times10^{-4}$~s$^{-1}$ ($1/\kappa=\tauintact$~min) and $N=n_b\frac43\pi b^3=\nbeesHos$ bees for a full sphere and half as many for a half sphere; 250 bees have $b=\bfitOno$~cm as a full sphere and 3.2~cm as a half sphere. A fixed output fitted with $\kappa$ free implies $h=\kappa_{\text{fit}}\,b\rho c/3$: \himpliedMzeroHos{} and \himpliedMzeroOno~W\,m$^{-2}$\,K$^{-1}$.

\emph{Digitisation.} Curves were separated by colour (Hosono) or as dot components (Ono) and calibrated on the tick marks. Against an independent manual digitisation the median difference is \digMedBall~K (ball) and \digMedThorax~K (thorax).

\section{Where in the ball is the heat produced? Four schemes compared}\label{app:schemes}
Because the records give only the temperature near the centre, the model assumes where the bees produce heat rather than measuring it. To see how much the records constrain it, we fitted four schemes of the conducting ball \eqref{eq:pde} to the centre temperature with the script \texttt{25\_regulation\_schemes.py}, all with a set point that drifts as in \eqref{eq:thermostat} and an output between zero and a ceiling $a$:
\begin{itemize}
\item \emph{local}: every bee is a local thermostat, $g/\rho c=\clip_{[0,a]}(\mu[\theta_{\text{ref}}(t)-\theta(r,t)])$, as in \cref{sec:local} but with the output bounded;
\item \emph{central}: every bee responds to the temperature at the centre, $\theta(0,t)$, so the output is the same everywhere;
\item \emph{two zones}: bees within $r<b/2$ as in the local scheme, outer bees aiming at a set point lower by a fitted $\Delta$;
\item \emph{core}: only bees within $r<b/2$ heat, as in the local scheme, and the outer bees are passive. This is a limiting case: in thermography of small balls the hottest bees are in the core, but the outer bees also heat~\cite{Stabentheiner2007}.
\end{itemize}
The equations were solved by finite volumes: 40 shells of width $\Delta r=b/40$ exchange heat through conductances $kA_i/\Delta r$, the outer shell loses heat through half a shell and the surface film in series, and the centre temperature is extrapolated as $(9\theta_1-\theta_2)/8$. With the output allowed to become negative, this agrees with the series of \cref{app:spatial} to \num{\rscheckFV}~K.

\begin{table}[h]\centering\small
\caption{Four regulation schemes fitted to the centre temperature. $P_{\max}$: largest heat per bee at the onset; core and outer: mean heat per bee within and outside $r=b/2$, and $\Delta T$: centre minus surface, 15~min after the start of the record. The AIC is descriptive only (\cref{app:aic}).}
\label{tab:schemes}
\begin{tabular}{@{}lrrrrrr@{}}\toprule
Scheme & RMSE (K) & AIC & $\delta$ (K\,min$^{-1}$) & $P_{\max}$ (mW) & core / outer (mW) & $\Delta T$ (K)\\\midrule
\multicolumn{7}{@{}l}{\emph{\Am{} $\times$ V.~simillima} (Hosono \emph{et al.}, Fig.~2A; $b=\bball$~cm)}\\
local & \rsrmseLocalHos & \rsaicLocalHos & \rsdeltaLocalHos & \rsPmaxLocalHos & \rsPcoreLocalHos{} / \rsPouterLocalHos & \rsdTLocalHos\\
central & \rsrmseCentralHos & \rsaicCentralHos & \rsdeltaCentralHos & \rsPmaxCentralHos & \rsPcoreCentralHos{} / \rsPouterCentralHos & \rsdTCentralHos\\
two zones & \rsrmseTwozoneHos & \rsaicTwozoneHos & \rsdeltaTwozoneHos & \rsPmaxTwozoneHos & \rsPcoreTwozoneHos{} / \rsPouterTwozoneHos & \rsdTTwozoneHos\\
core & \rsrmseCoreHos & \rsaicCoreHos & \rsdeltaCoreHos & \rsPmaxCoreHos & \rsPcoreCoreHos{} / \rsPouterCoreHos & \rsdTCoreHos\\\midrule
\multicolumn{7}{@{}l}{\emph{\Ac{} $\times$ V.~simillima} (Ono \emph{et al.}, Fig.~2; $b=\bfitOno$~cm)}\\
local & \rsrmseLocalOno & \rsaicLocalOno & \rsdeltaLocalOno & \rsPmaxLocalOno & \rsPcoreLocalOno{} / \rsPouterLocalOno & \rsdTLocalOno\\
central & \rsrmseCentralOno & \rsaicCentralOno & \rsdeltaCentralOno & \rsPmaxCentralOno & \rsPcoreCentralOno{} / \rsPouterCentralOno & \rsdTCentralOno\\
two zones & \rsrmseTwozoneOno & \rsaicTwozoneOno & \rsdeltaTwozoneOno & \rsPmaxTwozoneOno & \rsPcoreTwozoneOno{} / \rsPouterTwozoneOno & \rsdTTwozoneOno\\
core & \rsrmseCoreOno & \rsaicCoreOno & \rsdeltaCoreOno & \rsPmaxCoreOno & \rsPcoreCoreOno{} / \rsPouterCoreOno & \rsdTCoreOno\\\bottomrule
\end{tabular}
\end{table}

\begin{figure}[h]\centering
\includegraphics[width=\textwidth]{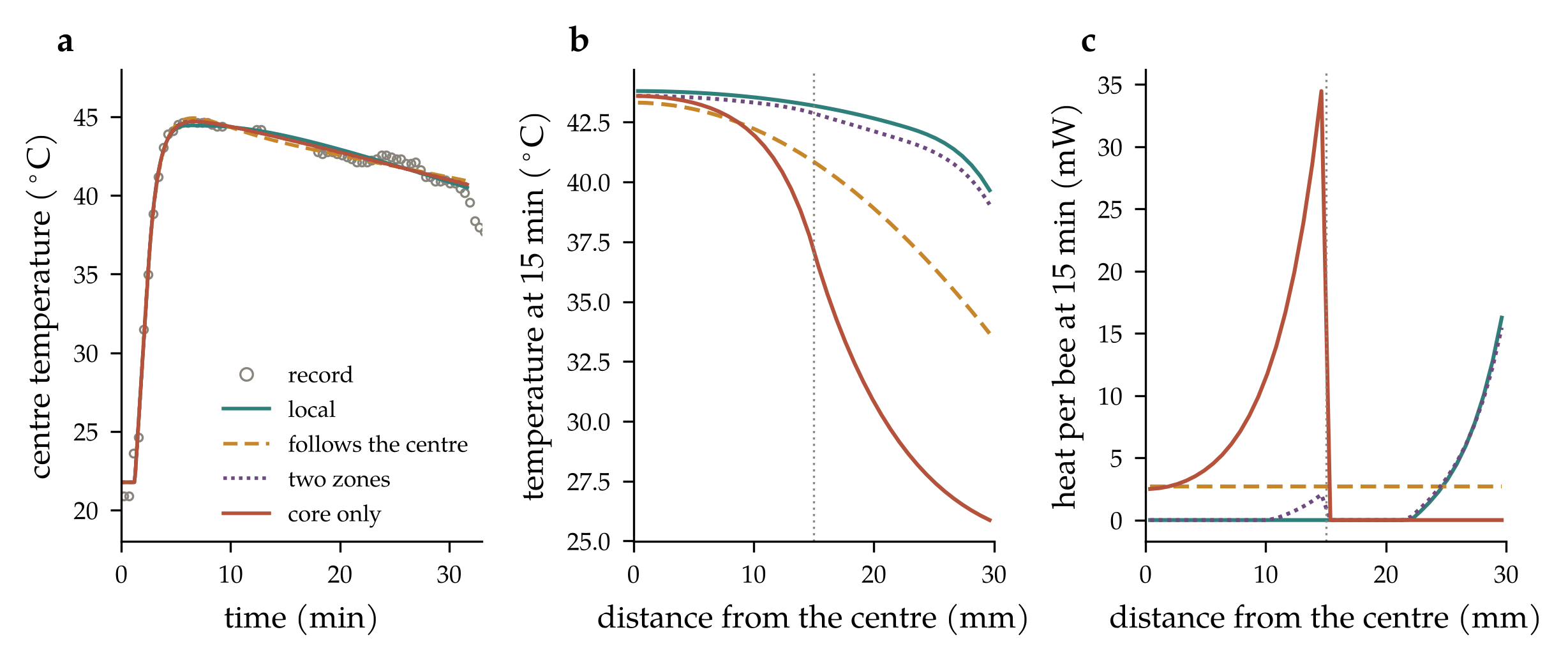}
\caption{\textbf{The centre record cannot tell which bees heat.} Four regulation schemes fitted to the centre of the \Am{} ball~\cite{Hosono2017}: every bee a local thermostat (teal), every bee following the centre (amber, dashed), two zones with the outer bees aiming lower (plum, dotted) and only the core heating (terracotta). (a) Record and fitted centre temperature. (b) Temperature and (c) heat per bee against the distance from the centre, 15~min after the start; dotted line: edge of the core, $b/2$.}
\label{fig:S4}
\end{figure}

All four schemes reproduce both records closely (\cref{tab:schemes}, \cref{fig:S4}a): RMSE \rsrmseMinHos--\rsrmseMaxHos~K for \Am{} and \rsrmseMinOno--\rsrmseMaxOno~K for \Ac. The AIC is lowest for the core scheme (\rsdAICcoreLocalHos{} and \rsdAICcoreLocalOno{} below the local thermostat), but with the effective number of points no scheme differs from the local thermostat by more than \dAICeffSchemeMax{} (\cref{app:aic}). The largest difference between any two schemes is \dAICeffSchemeSpread{} (core against central, \Ac{} record), so the records do not clearly favour any scheme. A core of $2b/3$, or a sensor 5~mm from the centre, changes the RMSE by at most \rssensdRMSE~K.

The fits agree that the output falls after the peak, that the set point drifts (\rsdeltaMinHos--\rsdeltaMaxHos~K\,min$^{-1}$ for \Am{} and \rsdeltaMinOno--\rsdeltaMaxOno~K\,min$^{-1}$ for \Ac) and that at the onset the bees around the sensor produce \rsPmaxMin--\rsPmaxMax~mW each (\cref{sec:capacity}). They leave open where the heat is produced; how cool the surface is (\rsdTMinHos--\rsdTMaxHos~K below the centre in the \Am{} ball; \cref{fig:S4}b,c); the mean heat per bee on the plateau, \rsPmeanMin--\rsPmeanMax~mW, below the single-temperature estimate because a cooler surface loses less heat; how much the heating bees cut their output after the peak, from \heatholdratioOno--\heatholdratioHos-fold if all bees share the work to about \rscutCoreHos-fold if only the core heats (\rsPmaxCoreHos{} to \rsPcoreCoreHos~mW in the \Am{} ball); and the set point, \rsTrefMin--\rsTrefMax$\degC$. Bounding the output at zero also removes a weakness of the linear local thermostat of \cref{sec:local}, whose core bees absorb heat late in the plateau, when the core lies above the falling set point: for the same parameters the bound raises the centre temperature at the end of the \Am{} record by \rsfloorEnd~K and fits at least as well (RMSE \rsrmseLocalHos{} against \rmseStwoHos~K).

\section{Model comparison and autocorrelated residuals}\label{app:aic}
Parameters minimise $\mathrm{RSS}=\sum_i[T_{\text{model}}(t_i)-T_i]^2$ within bounds, from several starting points; standard errors are the square roots of the diagonal of $(J^\top J)^{-1}\mathrm{RSS}/(n-p)$, with $J$ the Jacobian of the residuals. For independent Gaussian errors, least squares is maximum likelihood, and Akaike's criterion~\cite{Akaike1974}, without the terms common to all models fitted to the same points, is $\mathrm{AIC}=n\ln(\mathrm{RSS}/n)+2p$.

Our models are deterministic, and this error model does not hold for our data. The residuals come mostly from what each model leaves out and, to a lesser extent, from digitisation, both of which vary smoothly in time, and the number of points is set by how finely the figures were digitised: digitising a curve twice as densely would double every AIC difference without adding information. The lag-1 autocorrelation of the residuals is \rhoBestHos{} and \rhoBestOno{} for the best fit of each record, and \rhoNoDriftMinHos--\rhoNoDriftMaxHos{} (\Am) and \rhoNoDriftMinOno--\rhoNoDriftMaxOno{} (\Ac) for the models without drift, whose residuals are dominated by a systematic misfit. If the residuals form a first-order autoregressive process with lag-1 autocorrelation $\rho_1$, then for large $n$ the variance of their mean is $(\sigma^2/n)(1+\rho_1)/(1-\rho_1)$, the variance of the mean of
\begin{equation}
n_{\text{eff}}=n\,\frac{1-\rho_1}{1+\rho_1}
\label{eq:neff}
\end{equation}
independent residuals. Taking $\rho_1$ from the best fit of each record gives $n_{\text{eff}}=\nEffHos$ (\Am, $n=\nHos$) and \nEffOno{} (\Ac, $n=\nOno$). We used the same $n_{\text{eff}}$ for all models of a record, including the four schemes of \cref{app:schemes}, and recomputed $\mathrm{AIC}_{\text{eff}}=n_{\text{eff}}\ln(\mathrm{RSS}/n)+2p$ (\cref{tab:aiccomp}).

\begin{table}[h]\centering\small
\caption{AIC differences between models, with all points ($n$) and with the effective number of independent points ($n_{\text{eff}}$). Positive values favour the first model named.}
\label{tab:aiccomp}
\begin{tabular}{@{}llrr@{}}\toprule
Comparison & Record & $\Delta$AIC ($n$) & $\Delta$AIC ($n_{\text{eff}}$)\\\midrule
Drifting vs fixed set point & Hosono & $240.5$ & $61.1$\\
Drifting vs fixed set point & Ono & $127.3$ & $15.2$\\
Ceiling vs no ceiling & Hosono & $19.4$ & $3.6$\\
Drifting thermostat vs fixed output & Hosono & $249.9$ & $62.1$\\
Drifting thermostat vs fixed output & Ono & $127.9$ & $15.3$\\
Centre-following vs local thermostat & Hosono & $-3.3$ & $-0.8$\\
Two zones vs local thermostat & Hosono & $7.5$ & $0.5$\\
Core heats vs local thermostat & Hosono & $9.0$ & $2.4$\\
Centre-following vs local thermostat & Ono & $-28.2$ & $-3.8$\\
Two zones vs local thermostat & Ono & $10.2$ & $-0.4$\\
Core heats vs local thermostat & Ono & $21.2$ & $2.8$\\
\bottomrule
\end{tabular}

\end{table}

The drift of the set point survives the correction: its advantage falls from \dAICdriftHos{} to \dAICeffDriftHos{} (\Am) and from \dAICdriftOno{} to \dAICeffDriftOno{} (\Ac), and the hold-out test supports it independently (\cref{app:holdout}). The advantage of the drifting thermostat over a fixed output also stays large (\dAICeffFixedHos{} and \dAICeffFixedOno), but it comes from the drift: with a fixed set point it is about 1 or less. The main text rejects the fixed output on physical grounds. The advantage of the ceiling in the \Am{} record falls from \dAICceilHos{} to \dAICeffCeilHos{} and cannot be interpreted; the ceiling is kept for the physiological reason given in the main text. The differences between the local thermostat and the other three schemes fall to at most \dAICeffSchemeMax. The autoregressive approximation and a single $\rho_1$ per record make $n_{\text{eff}}$ a rough estimate, so the corrected differences should be read as orders of magnitude. The AIC differences of the hornet fits were not recomputed; the evidence for the hornet's own heat rests on the model-free test.

\section{Hold-out prediction}\label{app:holdout}
\begin{figure}[h]\centering
\includegraphics[width=\textwidth]{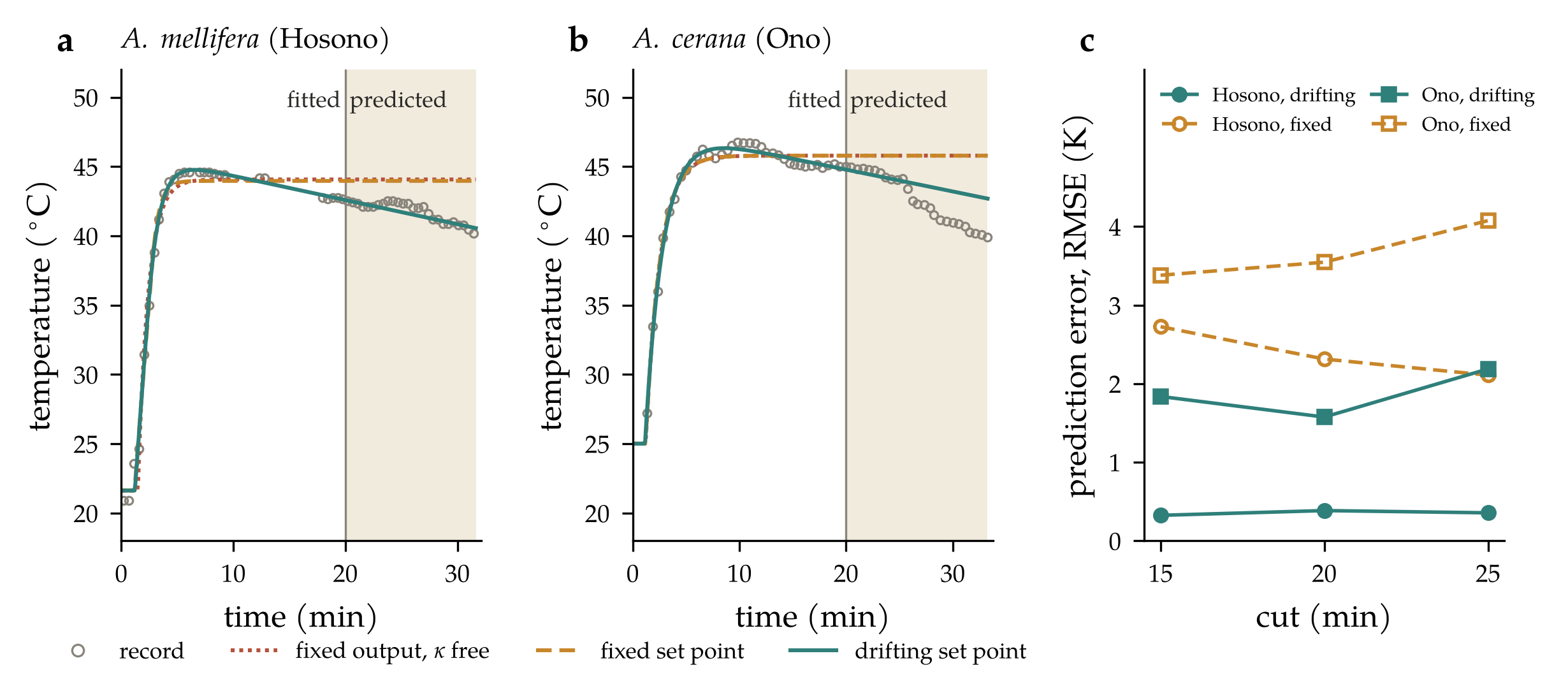}
\caption{\textbf{Hold-out prediction.} (a,b) Each model was fitted only to the record before \hoCut~min (left of the vertical line) and then predicted the rest (shaded): fixed output with $\kappa$ free (dotted), thermostat with a fixed set point (dashed) and with a drifting set point (solid; saturated for the \Am{} record, linear for the \Ac{} record, where the two coincide). Circles: records. (c) Prediction error against the cut time, for the drifting thermostat (best of saturated and linear) and for the fixed set point.}
\label{fig:holdout}
\end{figure}

A test that makes no assumption about the errors is to ask each model to predict data that it has not seen. Each of the four single-temperature models (fixed output with $\kappa$ free; thermostat with a fixed set point; saturated and linear thermostats with a drifting set point) was fitted only to the record up to a cut time $t_{\text{cut}}$, with the same bounds, starting points and fixed parameters as in the main text, and then used to predict the rest of the fitting window (\cref{tab:holdout}, \cref{fig:holdout}). The main cut is $t_{\text{cut}}=\hoCut$~min; cuts at \hoCutMin{} and \hoCutMax~min test the sensitivity. The local thermostat was not included, because it fits the records as closely as the linear single-temperature thermostat (\cref{tab:fits}).

\begin{table}[h]\centering\small
\caption{Hold-out prediction: RMSE (K) of the prediction on the points after the cut, with the mean error (prediction minus record, K) in brackets.}
\label{tab:holdout}
\resizebox{\textwidth}{!}{\begin{tabular}{@{}lrrrrrr@{}}\toprule
Record & cut (min) & held-out points & \shortstack{fixed output\\($\kappa$ free)} & \shortstack{fixed\\set point} & \shortstack{saturated,\\drifting} & \shortstack{linear,\\drifting}\\\midrule
Hosono & 15 & 61 & 2.87 ($+2.77$) & 2.73 ($+2.62$) & 0.97 ($+0.89$) & 0.32 ($+0.03$)\\
Hosono & 20 & 51 & 2.41 ($+2.31$) & 2.31 ($+2.20$) & 0.38 ($-0.19$) & 0.48 ($-0.34$)\\
Hosono & 25 & 29 & 2.16 ($+2.06$) & 2.11 ($+2.01$) & 0.39 ($+0.09$) & 0.36 ($+0.01$)\\
Ono & 15 & 34 & 3.38 ($+2.85$) & 3.38 ($+2.85$) & 1.84 ($+1.34$) & 1.84 ($+1.34$)\\
Ono & 20 & 24 & 3.55 ($+3.10$) & 3.55 ($+3.10$) & 1.58 ($+1.06$) & 1.58 ($+1.06$)\\
Ono & 25 & 15 & 4.08 ($+3.92$) & 4.08 ($+3.91$) & 2.19 ($+2.02$) & 2.19 ($+2.02$)\\
\bottomrule
\end{tabular}
}
\end{table}

In the \Am{} record the drifting thermostat predicts the held-out part with an RMSE of \hoDriftMinHos--\hoDriftMaxHos~K over the three cuts, close to its error when fitted to the whole record except for the saturated version at the \hoCutMin-min cut. Without drift the error is \hoNoDriftMinHos--\hoNoDriftMaxHos~K, and the models predict a ball that is too hot by $\hoBiasNoDriftMinHos$ to $\hoBiasNoDriftMaxHos$~K on average, because they keep the plateau flat. In the \Ac{} record the drift reduces the prediction error from \hoNoDriftMinOno--\hoNoDriftMaxOno~K to \hoDriftMinOno--\hoDriftMaxOno~K, but the prediction is still too hot, by $\hoBiasDriftMinOno$ to $\hoBiasDriftMaxOno$~K, because the record falls faster near its end than a linear drift fitted to its earlier part predicts (\cref{fig:holdout}c). The test supports a decline that neither a fixed set point nor a fixed output can capture, but it does not identify its cause. It rests on two single records and three cut times, and the held-out parts are short (\hoNtestHos{} and \hoNtestOno{} points at the main cut) and autocorrelated.

\section{A two-mode heating rule}\label{app:twomode}
Here we asked whether a simpler rule, in which nothing changes slowly, could produce the decline of the plateau (\texttt{scripts/26\_two\_mode.py}). Every bee starts heating at a high rate $a_H$ at the time $t_0$; when the temperature where it sits first reaches a threshold $T_{\text{th}}$, it switches for good to a maintenance rate $a_M$. As for $a$ in the main text, $a_H$ and $a_M$ are heating rates of the ball, and the heat per bee is $P=c\,m_b\,a$. The rule has four parameters ($t_0$, $a_H$, $a_M$, $T_{\text{th}}$), as many as the linear thermostat with a drifting set point; records, fitting windows, radii, $h$, $k$ and $\kappa$ are as in the main text.

The phrase ``where it sits'' can be read in two ways. In the \emph{single-temperature} version all bees switch together when the ball reaches $T_{\text{th}}$, at the time $t_{\text{th}}$. With $\theta_0$ the excess before heating starts and $\theta_{\text{th}}=T_{\text{th}}-\Tinf$,
\begin{equation}
\theta(t)=\begin{cases}\theta_0\,e^{-\kappa(t-t_0)}+\dfrac{a_H}{\kappa}\bigl(1-e^{-\kappa(t-t_0)}\bigr), & t_0\le t<t_{\text{th}},\\[8pt]
\theta_{\text{th}}\,e^{-\kappa(t-t_{\text{th}})}+\dfrac{a_M}{\kappa}\bigl(1-e^{-\kappa(t-t_{\text{th}})}\bigr), & t\ge t_{\text{th}}.\end{cases}
\label{eq:twomode}
\end{equation}
In the \emph{local} version the bees of each shell of the conducting ball \eqref{eq:pde} switch when the temperature of that shell reaches their threshold, and the centre temperature is compared with the record. The thresholds of the bees in a shell are spread uniformly over \tmSpread~K around $T_{\text{th}}$, so that the fraction of switched bees rises from 0 to 1 as the highest temperature reached by the shell passes through this interval. With a single sharp threshold, the inner shells, which the heat of the outer layer keeps close to $T_{\text{th}}$, switch or not depending on rounding; the misfit then jumps between neighbouring parameter values, and the best fit could not be found reproducibly. The spread makes the fitted curve a continuous function of the parameters. We solved the local version by finite volumes, with \tmNshell{} shells refined towards the surface and implicit time steps of \tmDt~s; the output in each step is computed from the mean switched fraction before and after the step. The single-temperature version was fitted from 19 starting points. For the local version, whose misfit has several shallow minima, we computed the response for a grid of \tmGridPoints{} combinations of $a_H$, $a_M$ and $T_{\text{th}}$. Because $t_0$ only shifts the response in time, it was optimised for each combination (up to \tmTzeroMax~s), and the three best separate combinations were refined by a compass search, which uses no random starting points. $a_H$ was bounded by \tmAhMax~K\,s$^{-1}$ (\tmPhighMax~mW per bee, well above the highest output measured in bees, \PforagerStab~mW). Both versions were tested by hold-out prediction as in \cref{app:holdout}.

\begin{table}[h]\centering\small
\caption{Two-mode heating rule fitted to the centre temperature, compared with the thermostats of \cref{tab:fits}. Prediction: RMSE on the points after \hoCut~min when the model is fitted only to the first \hoCut~min, with the mean error (prediction minus record) in brackets (\cref{app:holdout}). $a_H$ and $a_M$: heating rates of the high and maintenance modes, with the heat per bee in brackets.}
\label{tab:twomode}
\resizebox{\textwidth}{!}{%
\begin{tabular}{@{}lrllll@{}}\toprule
Model & RMSE (K) & Prediction (K) & $a_H$ (K\,s$^{-1}$) [mW] & $a_M$ (K\,s$^{-1}$) [mW] & $T_{\text{th}}$ ($^\circ$C)\\\midrule
\multicolumn{6}{@{}l}{\emph{\Am{} $\times$ V.~simillima} (Hosono \emph{et al.}, Fig.~2A)}\\
Two modes, single temperature & \tmRmseWHos & \tmHoRmseWHos{} ($\tmHoBiasWHos$) & \tmGhWHos{} [\tmPhighWHos] & \tmGmWHos{} [\tmPmaintWHos] & \tmTsWHos\\
Two modes, local & \tmRmseLHos & \tmHoRmseLHos{} ($\tmHoBiasLHos$) & \tmGhLHos{} [\tmPhighLHos] & \tmGmLHos{} [\tmPmaintLHos] & \tmTsLHos\\
Thermostat, fixed set point & \rmseMoneHos & \hoRmseMoneHos{} ($\hoBiasMoneHos$) & & & \\
Saturated thermostat, drifting set point & \rmseMtwoHos & \hoRmseMtwoHos{} ($\hoBiasMtwoHos$) & & & \\
Linear thermostat, drift (closed form) & \rmseMthreeHos & \hoRmseMthreeHos{} ($\hoBiasMthreeHos$) & & & \\\midrule
\multicolumn{6}{@{}l}{\emph{\Ac{} $\times$ V.~simillima} (Ono \emph{et al.}, Fig.~2)}\\
Two modes, single temperature & \tmRmseWOno & \tmHoRmseWOno{} ($\tmHoBiasWOno$) & \tmGhWOno{} [\tmPhighWOno] & \tmGmWOno{} [\tmPmaintWOno] & \tmTsWOno\\
Two modes, local & \tmRmseLOno & \tmHoRmseLOno{} ($\tmHoBiasLOno$) & \tmGhLOno{} [\tmPhighLOno] & \tmGmLOno{} [\tmPmaintLOno] & \tmTsLOno\\
Thermostat, fixed set point & \rmseMoneOno & \hoRmseMoneOno{} ($\hoBiasMoneOno$) & & & \\
Linear thermostat, drift (closed form) & \rmseMthreeOno & \hoRmseMthreeOno{} ($\hoBiasMthreeOno$) & & & \\\bottomrule
\end{tabular}}
\end{table}

\begin{figure}[h]\centering
\includegraphics[width=\textwidth]{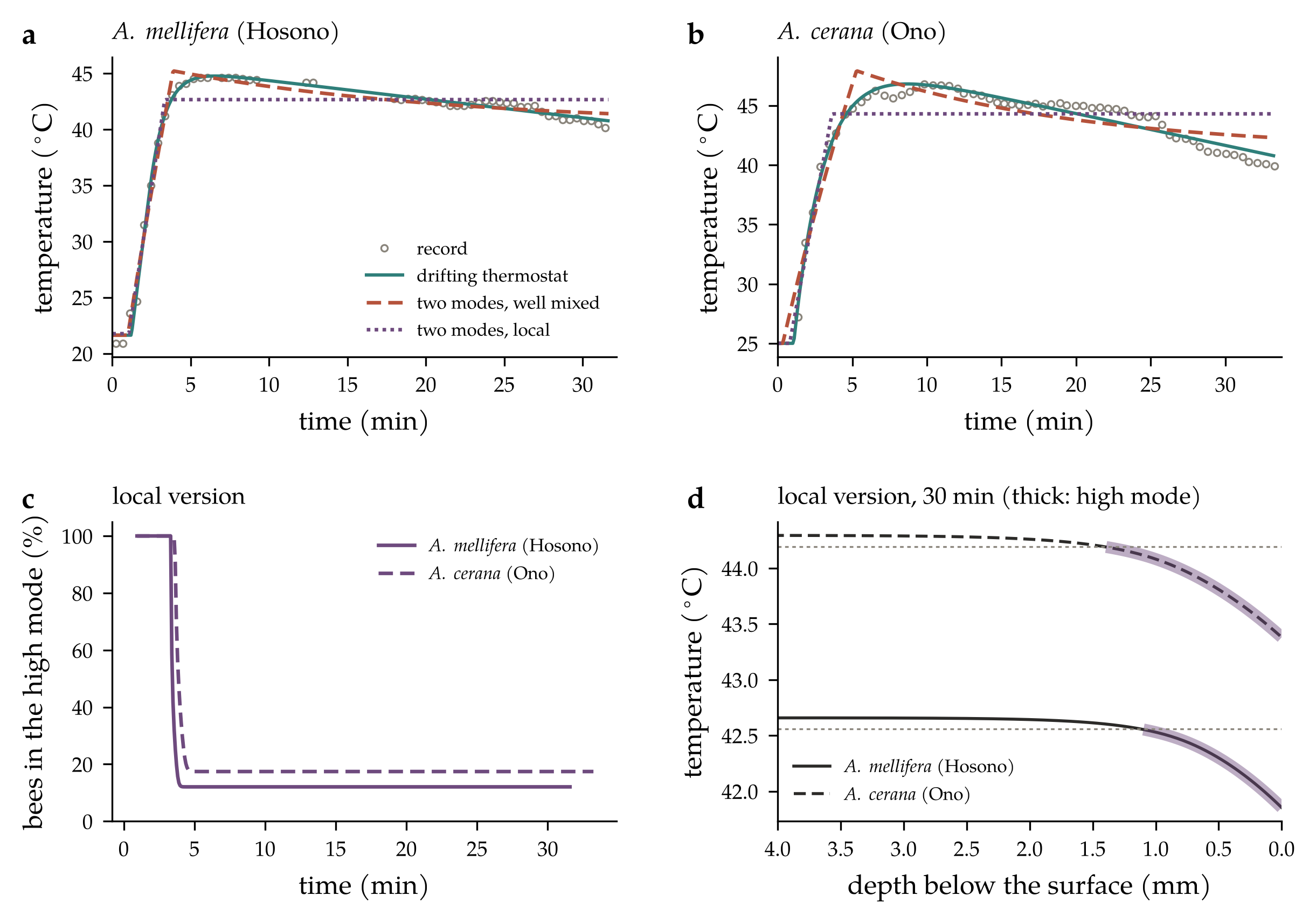}
\caption{Two-mode heating rule. (a,b) Records (circles), the drifting thermostat of the main text (solid) and the two versions of the rule: single temperature, where the whole ball switches at once (dashed), and local, where the bees of each shell switch when the temperature of that shell reaches their threshold (dotted). (c) Local version: percentage of the bees still in the high mode. (d) Local version: temperature in the outer 4~mm of the ball 30~min after the start of each record; the thick segments are the shells in which most bees are still in the high mode, and the dashed lines mark $T_{\text{th}}$. Panels c and d are model outputs.}
\label{fig:twomode}
\end{figure}

Neither version fits the records as well as the drifting thermostat (\cref{tab:twomode}, \cref{fig:twomode}a,b). The single-temperature version reaches an RMSE of \tmRmseWHos~K (\Am) and \tmRmseWOno~K (\Ac) and predicts the held-out part with \tmHoRmseWHos{} and \tmHoRmseWOno~K, against \rmseMtwoHos{} and \rmseMthreeOno~K, and \hoRmseMtwoHos{} and \hoRmseMthreeOno~K, for the drifting thermostat. It declines because after the switch the bees produce \tmPmaintWHos{} and \tmPmaintWOno~mW each, \tmHoldPctWHos\% and \tmHoldPctWOno\% of the \tmPholdWHos{} and \tmPholdWOno~mW needed to hold the ball at $T_{\text{th}}$. The ball therefore relaxes towards \tmTasymWHos{} and \tmTasymWOno$\degC$ with the time constant $1/\kappa$ (\tmTauHos{} and \tmTauOno~min; \cref{eq:twomode}): the rate of the decline is set by the heat losses, not by the bees, and the peak is a corner at $T_{\text{th}}$, which in the \Ac{} record lies above the highest recorded temperature (\tmTsWOno{} against \TmaxOno$\degC$). Letting $\kappa$ vary lowers the RMSE to \tmKfRmseHos{} and \tmKfRmseOno~K, but only with $a_M=0$, at its lower bound, and with a $\kappa$ that corresponds to $h\approx\tmKfHHos$ and \tmKfHOno~W\,m$^{-2}$\,K$^{-1}$, far below the estimate of \hball~W\,m$^{-2}$\,K$^{-1}$; we consider this implausible.

The local version fits with an RMSE of \tmRmseLHos{} and \tmRmseLOno~K, close to the thermostat with a fixed set point (\rmseMoneHos{} and \rmseMoneOno~K), and hardly declines. Bees near the surface lose heat to the air, so the temperature where they sit never reaches their threshold, and they keep heating at the rate $a_H$. At the end of the records this outer layer, in which most bees are still in the high mode, is \tmLayerHos~mm (\Am) and \tmLayerOno~mm (\Ac) thick, and \tmFracHighHos\% and \tmFracHighOno\% of all bees are still in the high mode (\cref{fig:twomode}c,d). Its heat keeps the interior, where the bees have switched and produce almost nothing, close to $T_{\text{th}}$: the centre ends at \tmTcEndLHos{} and \tmTcEndLOno$\degC$, against fitted thresholds of \tmTsLHos{} and \tmTsLOno$\degC$. A planar balance reproduces the thickness $d$ of the layer: if the interior is at $T_{\text{th}}$ and loses no heat, the heat produced in the layer must leave through the surface,
\begin{equation}
\rho c\,a_H\,d+\frac{h\,\rho c\,a_H\,d^2}{2k}=h\,(T_{\text{th}}-\Tinf),
\label{eq:twomodelayer}
\end{equation}
which gives $d\approx\tmLayerAnHos$ and \tmLayerAnOno~mm, close to the numerical values. On a uniform grid of 40 shells and on refined grids of 100 and 800 shells, the RMSE at the fitted parameters differs by at most \tmGridDiffMax~K from that on \tmNshell{} shells. Spreading the thresholds over 0.1 or 0.4~K instead of \tmSpread~K changes the best RMSE by at most \tmSpreadDiffMax~K. Allowing $a_H$ up to \tmAhWide~K\,s$^{-1}$ (\tmPhighWide~mW per bee) leaves the \Am{} fit unchanged and lowers the RMSE for \Ac{} to \tmWideRmseLOno~K, with $a_H$ at that bound. With a uniform source and no switch, the finite-volume solution agrees with the series of \cref{app:series} to within \tmCheckMax~K over a rise of \tmCheckT~K.

Within these two records and the physics of the main text, a single one-way switch with nearly the same threshold for all bees seems insufficient to reproduce the decline as well as a drifting set point. This does not exclude that bees heat in modes. Three variants were not tested here: a reversible switch, in which a bee returns to the high mode when the temperature where it sits falls (an on--off thermostat); thresholds that vary widely among bees (here they differ by at most \tmSpread~K), which would make the switch gradual (in honeybee nests, genetically diverse colonies regulate brood temperature more stably, which the authors attribute to differences among workers in the temperature at which they respond~\cite{Jones2004}); and movement of bees between the surface and the core, which would bring the local version closer to the single-temperature one. The first two are combined in \cref{app:onoff}. The outer layer, the surface temperature and the fraction of bees in each mode are predictions of the model, not observations.

\section{A candidate mechanism for the drift: on--off bees with different switch-off temperatures}\label{app:onoff}
The drifting set point of \cref{eq:thermostat} describes the records but is not a mechanism (\cref{sec:discussion}). Here we show that the same law can arise from two properties of individual bees: they stop heating at different temperatures, and each can keep heating only for a limited time. This covers two variants that \cref{app:twomode} left untested, a reversible on--off switch and switching temperatures that vary among bees~\cite{Jones2004}. The result is a sufficient mechanism, not a demonstrated one.

\subsection{Assumptions}
\begin{enumerate}
\item The ball has a single temperature $T$ and obeys \cref{eq:lumped}, with $\theta=T-\Tinf$.
\item A bee is either on or off. It heats at the full rate when $T<\vartheta$, its \emph{switch-off temperature}, and not at all when $T\ge\vartheta$. The switch is reversible, and $\vartheta$ differs among bees but does not change in any bee.
\item Each bee has a limited endurance: the total time for which it can heat is drawn from an exponential distribution with mean $\tau_{\mathrm e}$. The exponential distribution has no memory, so the chance that a heating bee stops for good in a short interval $\dd t$ is $\dd t/\tau_{\mathrm e}$, however long it has already been heating.
\item An exhausted bee either leaves the ball or stays in it without heating. We treat both cases. No bee is replaced.
\item When bees leave, the packing density is unchanged. With $\nu=N/N_0$ the fraction of the bees still in the ball, the radius is $b\,\nu^{1/3}$ and the loss rate $\kappa(\nu)=\kappa\,\nu^{-1/3}$.
\end{enumerate}

The exponential form of the endurance in item~3 is a choice made so that the derivation closes, not a property of bees that has been measured. It is the only distribution for which the hazard of stopping does not depend on the heating already done, which is what lets the cooling rate be written as \cref{eq:onoffrel,eq:onoffdelta} in terms of the state of the ball alone. A distribution with a peak would be more natural, and we checked that it does not matter for what the model is used for here. We refitted the model to the same record with gamma-distributed endurance (positive values only, with a peak; standard deviation 50\% and 32\% of the mean) and with all bees having the same endurance. The RMSE was 0.39, 0.40 and 0.42~K, against 0.39~K for the exponential, and the curves are indistinguishable except for a small flat stretch near 9~min when all endurances are equal. Refitting the proportional law with constant $\delta$ to each of these curves gave $\delta=0.173$--$0.177$~K\,min$^{-1}$ in all four cases. What the shape does change is (i) the mean endurance that is fitted, 7.0~min for the exponential and 8.3--8.6~min for the others, and (ii) the number of bees that leave: with the peaked forms 63--66\% of the bees remain at 30~min, against 50\% for the exponential, and almost none leave in the first 5~min. For these forms \cref{eq:onoffrel,eq:onoffdelta} still hold, but $\tau_{\mathrm e}$ must be replaced by the mean remaining endurance of the bees at the switch-off temperature just above $T$, which is shorter than the mean because those bees have been heating since the start; with the mean endurance itself the predicted cooling rate is 35--45\% too low. We therefore keep the exponential form for the algebra, and read $\tau_{\mathrm e}$ as an effective time and the numbers of bees that leave as properties of that assumption.

\subsection{Equations}
Let $\eta(\vartheta,t)\,\dd\vartheta$ be the number of bees with switch-off temperature between $\vartheta$ and $\vartheta+\dd\vartheta$ that can still heat, divided by $N_0$. Only the bees that are on use up their endurance, so
\begin{equation}
\partial_t\eta=-\frac{\eta}{\tau_{\mathrm e}}\,\ind[\vartheta>T(t)],\qquad \mathcal{H}(t)=\int_{T(t)}^{\infty}\eta(\vartheta,t)\,\dd\vartheta ,
\label{eq:onoffkin}
\end{equation}
where $\ind[\cdot]$ is 1 if the condition holds and 0 otherwise, and $\mathcal{H}$ is the number of bees that are heating, divided by $N_0$. All bees heat at the same rate when on, and $a$ is the heating rate of the ball when every bee in it is heating, so that
\begin{equation}
\frac{\dd T}{\dd t}=\frac{g}{\rho c}-\kappa(\nu)\,\theta,\qquad \frac{g}{\rho c}=a\,\frac{\mathcal{H}}{\nu},
\label{eq:onoffT}
\end{equation}
with $\nu=\int_{-\infty}^{\infty}\eta\,\dd\vartheta$ if exhausted bees leave and $\nu=1$ if they stay.

\subsection{The proportional law is an average over switches}
Before any bee tires, $\nu=1$ and $g/\rho c=a\,[1-F(T)]$, where $F$ is the cumulative distribution of $\vartheta$. If $\vartheta$ is spread uniformly between $T_{\text{ref},0}-a/\mu$ and $T_{\text{ref},0}$, this is exactly \cref{eq:thermostat} with $\delta=0$, ceiling included. For any other distribution the same law holds locally, with gain $\mu=a\,F'(T)$ and set point $\Tref=T+[1-F(T)]/F'(T)$. The gain measures how many bees switch per kelvin; no bee needs to sense how far it is from a target.

\subsection{Limited endurance makes the set point fall}
Suppose the ball cools at the rate $v=-\dd T/\dd t>0$. Bees are then recruited at the lower end of the interval in \cref{eq:onoffkin}. Differentiating $\mathcal{H}$,
\begin{equation*}
\frac{\dd \mathcal{H}}{\dd t}=\int_T^\infty\partial_t\eta\,\dd\vartheta-\eta_T\frac{\dd T}{\dd t}=-\frac{\mathcal{H}}{\tau_{\mathrm e}}+\eta_T\,v,\qquad\eta_T=\eta(T,t).
\end{equation*}
Define $\chi=\mathcal{H}/\eta_T$. From \cref{eq:onoffT}, $g/\rho c=\mu\,\chi$ with the local gain $\mu=a\,\eta_T/\nu$, so $\chi=\Tref-T$ is the distance of the ball below its set point. Then, without further approximation,
\begin{equation}
v=\frac{\chi}{\tau_{\mathrm e}}+\chi\,\frac{\dd\ln \mathcal{H}}{\dd t}.
\label{eq:onoffv}
\end{equation}
On the plateau $\mathcal{H}$ changes slowly. Write $\mathcal{H}=\nu\varphi$, where $\varphi=\mathcal{H}/\nu=(\kappa(\nu)\theta-v)/a$ is the fraction of the bees present that are heating. If exhausted bees leave, $\dd\ln\nu/\dd t=-\varphi/\tau_{\mathrm e}$, and for $v\ll\kappa\theta$, $\dd\ln\varphi/\dd t\simeq\varphi/(3\tau_{\mathrm e})-v/\theta$. Substituting in \cref{eq:onoffv},
\begin{equation}
v\simeq\frac{\chi\,(1-2\varphi/3)}{\tau_{\mathrm e}\,(1+\chi/\theta)} .
\label{eq:onoffrel}
\end{equation}
If exhausted bees stay, $\nu$ and $\kappa$ are constant and the factor $1-2\varphi/3$ is absent. The drifting thermostat of \cref{eq:closed} cools at the late rate $\mu\delta/(\mu+\kappa)=\delta/(1+\kappa/\mu)$, and $\chi/\theta\simeq\kappa/\mu$, so the two factors cancel and
\begin{equation}
\delta\simeq\frac{\Tref-T}{\tau_{\mathrm e}}\Big(1-\frac{2\varphi}{3}\Big)\quad\text{(bees leave)},\qquad
\delta\simeq\frac{\Tref-T}{\tau_{\mathrm e}}\quad\text{(bees stay)}.
\label{eq:onoffdelta}
\end{equation}
In words, the set point falls by about its distance above the ball temperature in each endurance time, because the bees that aim highest are the ones that are heating, and therefore the ones that tire. In the simulations described below, \cref{eq:onoffrel} agrees with the cooling rate to within 0.01~K\,min$^{-1}$ between 10 and 30~min, in both cases. The cooling rate is not exactly constant: it falls from about 0.20 to 0.13~K\,min$^{-1}$ (bees leave) or 0.19 to 0.14~K\,min$^{-1}$ (bees stay) over that interval.

With the main-text parameters for \Am{} ($\mu=\muMtwoHos$~s$^{-1}$, $\delta=\deltaMtwoHos$~K\,s$^{-1}$, $\kappa=\kappaball\times10^{-4}$~s$^{-1}$) and the mean excess on the plateau, $\theta=20.8$~K, we have $\chi=1.02$~K and $\varphi=0.086$, so \cref{eq:onoffrel} gives $\tau_{\mathrm e}=5.6$~min (bees leave) or 5.9~min (stay). For \Ac{} ($\mu=\muMthreeOno$~s$^{-1}$, $\delta=\deltaMthreeOno$~K\,s$^{-1}$, $b=\bfitOno$~cm, $a=0.2$~K\,s$^{-1}$) the values are $\chi=2.18$~K, $\varphi=0.080$ and $\tau_{\mathrm e}=6.9$ or 7.3~min.

\subsection{Numerical solution and fitting}
We solved \cref{eq:onoffkin,eq:onoffT} with \num{4000} equally probable values of $\vartheta$, a time step of 1~s, exact exponential updates of the temperature and of the fraction of bees still able to heat within each step, and a switch smoothed over 0.2~K. Fits were by bounded least squares for $t_0$, $a$, $\mu$, $T_{\text{ref},0}$ and $\tau_{\mathrm e}$, with $\vartheta$ uniform as above, so the number of free parameters equals that of the saturated drifting thermostat. The record used here is an independent digitisation of Fig.~2A of~\cite{Hosono2017} (212 points up to 31.6~min), not the points used in the main text; on these points the thermostat has an RMSE of 0.37~K with the main-text parameters and 0.35~K when refitted. For \Ac{} we compared the models with each other only: the bees with the main-text closed-form curve of \cref{eq:closed}. For \Ac{} the ceiling is not identified; the value $a=0.2$~K\,s$^{-1}$ used without fitting is the smallest that the linear law requires at the onset. The code is \texttt{scripts/27\_on\_off\_bees.py}.

\subsection{Results}
\begin{table}[h]\centering\small
\caption{On--off bees compared with the record and with the drifting thermostat of the main text. RMSE curve: difference from the thermostat with the main-text parameters. Leave/stay: fate of exhausted bees. No fitting: main-text $t_0$, $a$, $\mu$ and $T_{\text{ref},0}$, with $\tau_{\mathrm e}$ from \cref{eq:onoffrel}.}
\label{tab:onoff}
\resizebox{\textwidth}{!}{%
\begin{tabular}{@{}lrrrrrr@{}}\toprule
Model & $\tau_{\mathrm e}$ (min) & $\mu$ (s$^{-1}$) & $T_{\text{ref},0}$ ($^\circ$C) & $a$ (K\,s$^{-1}$) & RMSE record (K) & RMSE curve (K)\\\midrule
\multicolumn{7}{@{}l}{\emph{\Am{}}}\\
Drifting thermostat, main text & -- & \muMtwoHos & \TrefMtwoHos & \aMtwoHos & 0.37 & 0\\
Bees, no fitting, leave & 5.6 & \muMtwoHos & \TrefMtwoHos & \aMtwoHos & 0.56 & 0.47\\
Bees, no fitting, stay & 5.9 & \muMtwoHos & \TrefMtwoHos & \aMtwoHos & 1.71 & 1.72\\
Bees, fitted to the record, leave & 7.0 & 0.0137 & 47.5 & 0.198 & 0.39 & --\\
Bees, fitted to the record, stay & 7.4 & 0.0183 & 47.2 & 0.205 & 0.37 & --\\
Bees, fitted to the curve, leave & 6.7 & 0.0144 & 47.5 & 0.193 & -- & 0.09\\
Bees, fitted to the curve, stay & 7.3 & 0.0190 & 47.2 & 0.207 & -- & 0.06\\\midrule
\multicolumn{7}{@{}l}{\emph{\Ac{}}}\\
Bees, no fitting, leave & 6.9 & \muMthreeOno & \TrefMthreeOno & 0.2 & -- & 1.54\\
Bees, no fitting, stay & 7.3 & \muMthreeOno & \TrefMthreeOno & 0.2 & -- & 2.68\\
Bees, fitted to the curve, stay & 10.0 & 0.0074 & 54.0 & 0.177 & -- & 0.10\\\bottomrule
\end{tabular}}
\end{table}

\begin{figure}[h]\centering
\includegraphics[width=\textwidth]{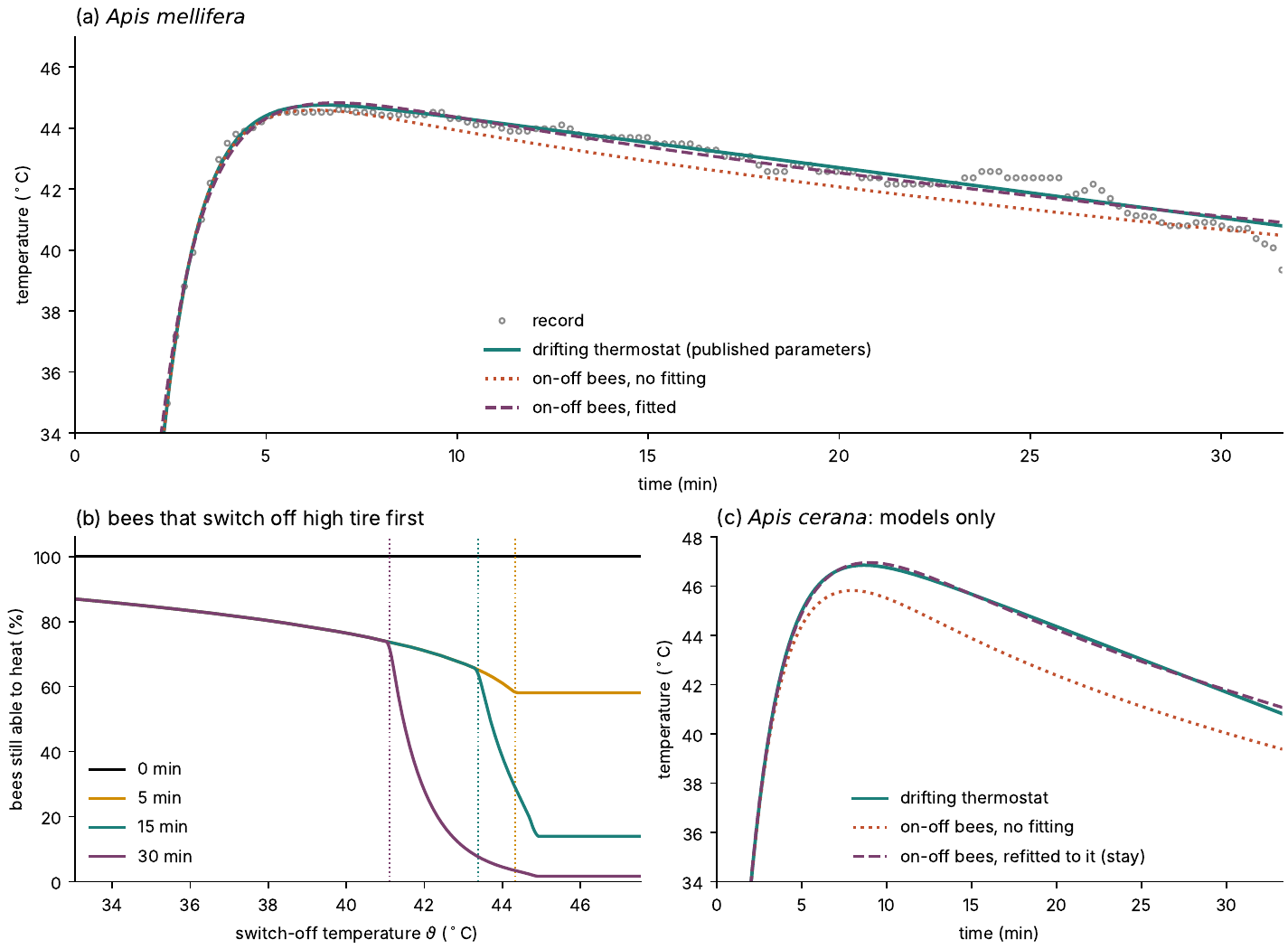}
\caption{\textbf{In the model, bees that switch off at different temperatures and tire reproduce the drifting thermostat.} (a) \Am{} record~\cite{Hosono2017} (independent digitisation), the drifting thermostat with the main-text parameters, and on--off bees without fitting and fitted to the record (exhausted bees leave). (b) Fitted case: fraction of the bees with each switch-off temperature that can still heat; dotted vertical lines: temperature of the ball at the same time. (c) \Ac{}: the main-text thermostat curve and on--off bees without fitting and fitted to that curve (exhausted bees stay); no record is shown.}
\label{fig:onoff}
\end{figure}

With the parameters fitted to it, the \Am{} record is reproduced about as well as by the drifting thermostat (\cref{tab:onoff}, \cref{fig:onoff}a), and the main-text curves of both species can be matched with an RMSE of at most 0.1~K. A normal instead of a uniform distribution of $\vartheta$ (mean 40.4$\degC$, standard deviation 5.1~K, bees leave) also fits the record (RMSE 0.41~K, $\tau_{\mathrm e}=7.1$~min). Without fitting, the agreement is poorer. Bees already tire while the ball warms up, which lowers the set point at the start of the plateau; \cref{eq:onoffdelta} gives the rate at which the set point falls afterwards, not this offset. The offset is larger when exhausted bees stay, and larger for \Ac{}, where the uniform distribution reaches down to the air temperature.

\subsection{What would test it, and limits}
The mechanism makes predictions that differ from those of a single set point lowered by every bee. The bees that tire should be those that were heating, about 1--2\% of the bees present per minute on the plateau. After rest, they should switch off at higher temperatures than the bees that stayed. If instead each bee lowers its own switch-off temperature, through heat stress or habituation, the temperature record would be the same and the two groups would not differ.

The limits are these. (i) A temperature record cannot tell this mechanism from a gradual change in every bee, and it does not require exhausted bees to leave. If they do, the fitted model keeps 73\%, 62\% and 50\% of the bees at 5, 15 and 30~min (more, 63--66\% at 30~min, if the endurance has a peak), whereas Abrol found 30--40\% of \Ac{} workers still in the ball after 25--30~min~\cite{Abrol2006} and Ono \emph{et al.}\ found their number usually constant for more than 30~min~\cite{Ono1987}, as if exhausted bees stayed or were replaced. (ii) The spread of switch-off temperatures needed is wide, about 14~K for the fitted uniform distribution, and has not been measured in defensive balls; the drift depends only on the number of bees per kelvin near the temperature of the ball. (iii) An endurance of 7~min at full output is about 28~J per bee. What would limit it is not known; participation in a hot ball does shorten the life of \Ac{} workers~\cite{Yamaguchi2018}. (iv) The predicted decline slows with time, whereas the \Ac{} record falls faster near its end. (v) The derivation assumes no replacement of bees and a single temperature, and the comparison uses one record. The exponential endurance is a convenience, justified above; it affects the fitted $\tau_{\mathrm e}$ and the number of bees that leave, not the quality of the fit.

\section{Symbols}\label{app:symbols}
Values are those used in the text; fitted values are given for the \Am{} record (Hosono \emph{et al.}) and the \Ac{} record (Ono \emph{et al.}), separated by a slash, from the saturated (\Am) and linear (\Ac) drifting thermostats and, for $\ell$ and $\Theta$, from the local thermostat.

{\small
\begin{longtable}{@{}>{\raggedright\arraybackslash}p{0.23\textwidth}>{\raggedright\arraybackslash}p{0.41\textwidth}>{\raggedright\arraybackslash}p{0.16\textwidth}l@{}}
\toprule
Symbol & Meaning & Value & Unit\\\midrule
\endfirsthead
\toprule
Symbol & Meaning & Value & Unit\\\midrule
\endhead
\bottomrule
\endfoot
\multicolumn{4}{@{}l}{\emph{Ball and heat transfer}}\\
$T$ & temperature of the ball, or at radius $r$ & -- & $^\circ$C\\
$\Tinf$ & air temperature & \TairHos{} / \TairOno & $^\circ$C\\
$\theta=T-\Tinf$ & excess temperature over the air & -- & K\\
$t$ & time & -- & s\\
$r$ & distance from the centre of the ball & -- & m\\
$b$ & radius of the ball (\Am: assumed, 2.0--3.4 tested) & \bball{} / \bfitOno & cm\\
$N$ & number of bees in a ball & -- & --\\
$m_b$ & mass of one bee \cite{Esch1960} & \mbee & g\\
$\rho_{\text{bulk}}$ & mass of bees per unit volume of ball & \rhobulk & kg\,m$^{-3}$\\
$n_b=\rho_{\text{bulk}}/m_b$ & bees per unit volume of ball & -- & m$^{-3}$\\
$c$ & specific heat of insect tissue \cite{Heinrich1993,Basak1996} & \ctissue & J\,kg$^{-1}$\,K$^{-1}$\\
$\rho c$ & heat capacity per unit volume of ball, $\rho_{\text{bulk}}c$ & \rhoc$\times10^{6}$ & J\,m$^{-3}$\,K$^{-1}$\\
$C_s$ & heat capacity per unit volume of a swarm, as listed by Basak \emph{et al.} \cite{Basak1996} & 1110--1850 & kJ\,m$^{-3}$\,K$^{-1}$\\
$k$ & effective thermal conductivity of a packed cluster \cite{Basak1996} & \kball & W\,m$^{-1}$\,K$^{-1}$\\
$\alpha=k/\rho c$ & thermal diffusivity: how fast heat spreads by conduction & \alphaball$\times10^{-7}$ & m$^2$\,s$^{-1}$\\
$h$ & heat-transfer coefficient from the surface to the air, convection plus radiation & \hball{} (\htotMin--\htotMax) & W\,m$^{-2}$\,K$^{-1}$\\
$h_c,\ h_r$ & convective and radiative parts of $h$ (\cref{app:params}) & \hconvMin--\hconvMax, \hradMin--\hradMax & W\,m$^{-2}$\,K$^{-1}$\\
$\varepsilon$ & emissivity of the surface of the ball & 0.95 & --\\
$D$ & diameter of the ball in the convection correlation & 4.5--6 & cm\\
$\mathrm{Ra}$ & Rayleigh number: strength of natural convection around the ball & $(\RaMin$--$\RaMax)\times10^5$ & --\\
$\mathrm{Bi}=hb/k$ & Biot number: resistance to conduction inside the ball ($b/k$) divided by resistance to heat loss at its surface ($1/h$). In the model, with $\mathrm{Bi}\ll1$ an unregulated ball is nearly uniform; with $\mathrm{Bi}\gtrsim1$ its surface is much cooler than its centre & \Biot{} ($b=\bball$~cm) & --\\
$\kappa=3h/(b\rho c)$ & rate at which the single-temperature ball loses its excess temperature; $1/\kappa=\tauintact$~min & \kappaball$\times10^{-4}$ ($b=\bball$~cm) & s$^{-1}$\\
$g$ & heat produced by the bees per unit volume of ball & -- & W\,m$^{-3}$\\
$P=c\,m_b\,g/\rho c$ & heat produced per bee & -- & mW\\
$\langle f\rangle$ & average of $f$ over the volume of the ball & -- & --\\[3pt]
\multicolumn{4}{@{}l}{\emph{Heat production (\cref{sec:laws,sec:local})}}\\
$a$ & ceiling of the heating rate in the model, the most the bees can produce (\PmaxMtwoHos~mW per bee) & \aMtwoHos{} / not reached & K\,s$^{-1}$\\
$\Tref(t)$ & set point: the temperature the bees aim at & -- & $^\circ$C\\
$T_{\text{ref},0}$ & set point when the ball forms & \TrefMtwoHos{} / \TrefMthreeOno & $^\circ$C\\
$\delta$ & rate at which the set point falls & \deltaminMtwoHos{} / \deltaminMthreeOno & K\,min$^{-1}$\\
$t_0$ & time at which the ball forms (fitted) & -- & s\\
$t'=(t-t_0)_+$ & time since the ball formed & -- & s\\
$\mu$ & gain: heating rate per kelvin below the set point; $1/\mu$ is the bees' response time & \muMtwoHos{} / \muMthreeOno & s$^{-1}$\\
$\lambda=\mu\rho c$ & the same gain per unit volume of ball & -- & W\,m$^{-3}$\,K$^{-1}$\\
$s=\mu+\kappa$ & rate at which the single-temperature ball approaches $T^*$ & -- & s$^{-1}$\\
$T^*$ & temperature at which a thermostat with a fixed set point settles, below the set point & -- & $^\circ$C\\
$T_{\text{init}}$ & temperature of the ball when it forms & -- & $^\circ$C\\
$T_{\text{sw}},\ t'_{\text{sw}}$ & temperature and time at which the saturated thermostat leaves its ceiling (\cref{app:lumped}) & -- & $^\circ$C, s\\
$\theta_{\text{ref}}=\Tref-\Tinf$ & set point as an excess over the air & -- & K\\
$\Delta$ & how much lower the outer bees aim in the two-zone scheme (\cref{app:schemes}) & \rsDeltaTwozoneHos{} / \rsDeltaTwozoneOno{} (bound) & K\\
$\theta_{\text{ss}}(r)$ & steady excess at radius $r$ with a local thermostat & -- & K\\
$s_m=\alpha\beta_m^2+\mu$ & decay rate of mode $m$ with a local thermostat & -- & s$^{-1}$\\
$\ell=\sqrt{k/\lambda}=1/\zeta$ & thickness of the outer layer where, in the model, the temperature falls: the distance heat spreads by conduction during the response time $1/\mu$ & \ellStwoHos{} / \ellStwoOno & mm\\
$\Theta=(b/\ell)^2=\mu b^2/\alpha$ & thermostat number: radius of the ball compared with $\ell$ & \ThetaStwoHos{} / \ThetaStwoOno & --\\[3pt]
\multicolumn{4}{@{}l}{\emph{Series solution (\cref{app:series})}}\\
$\beta_m$ & eigenvalues, roots of $\beta_mb\cot\beta_mb=1-\mathrm{Bi}$ & -- & m$^{-1}$\\
$X_m(r)=\sin(\beta_mr)/r$ & eigenfunctions: radial shape of mode $m$ & -- & m$^{-1}$\\
$N_m,\ \Phi_m,\ C_m$ & norm of $X_m$, projection of a constant on $X_m$, and $C_m=\Phi_m/N_m$ & -- & m, m$^2$, m\\
$U=r\theta,\ H=(\mathrm{Bi}-1)/b$ & auxiliary variable and constant & -- & K\,m, m$^{-1}$\\
$\bar\theta_m,\ \bar g_m$ & coefficients of $\theta$ and $g$ on mode $m$ & -- & K\,m$^2$, W\,m$^{-1}$\\
$M$ & number of modes kept in the series (\cref{fig:S1}) & -- & --\\[3pt]
\multicolumn{4}{@{}l}{\emph{Hornet (\cref{app:hornet})}}\\
$T_V$ & temperature of the hornet's thorax & -- & $^\circ$C\\
$T_{\text{env}}$ & temperature of its surroundings: side sensor (ball) or bottle air & -- & $^\circ$C\\
$\tau$ & time constant of the hornet: time to close about 63\% of a gap with its surroundings & \tauHornetMin--\tauHornetMax & min\\
$q(t)$ & hornet's own heat production divided by its heat capacity & -- & K\,s$^{-1}$\\
$A,\ t_p,\ \sigma$ & height, time of the peak and width of the Gaussian burst $q(t)$ & -- & K\,s$^{-1}$, s, s\\
$w(t,u)$ & weight of the temperature at time $u$ in the solution at time $t$, $\exp(-\int_u^t\tau^{-1})$ & -- & --\\[3pt]
\multicolumn{4}{@{}l}{\emph{Two-mode heating rule (\cref{app:twomode}); values from the single-temperature version}}\\
$a_H,\ a_M$ & heating rate of the ball in the high and in the maintenance mode & \tmGhWHos{} / \tmGhWOno; \tmGmWHos{} / \tmGmWOno & K\,s$^{-1}$\\
$T_{\text{th}}$ & temperature at which a bee switches from the high to the maintenance mode & \tmTsWHos{} / \tmTsWOno & $^\circ$C\\
$t_{\text{th}}$ & time at which the single-temperature ball reaches $T_{\text{th}}$ & -- & s\\
$d$ & thickness of the outer layer that stays in the high mode (local version) & \tmLayerHos{} / \tmLayerOno & mm\\[3pt]
\multicolumn{4}{@{}l}{\emph{On--off bees (\cref{app:onoff})}}\\
$\vartheta$ & switch-off temperature of a bee: it heats when $T<\vartheta$ & -- & $^\circ$C\\
$F$ & cumulative distribution of $\vartheta$ among the bees & -- & --\\
$\tau_{\mathrm e}$ & mean endurance: mean total time for which a bee can heat & -- & min\\
$\eta(\vartheta,t)$ & bees per kelvin of $\vartheta$ that can still heat, divided by $N_0$ & -- & K$^{-1}$\\
$\mathcal{H}$ & number of bees that are heating, divided by $N_0$ & -- & --\\
$N_0,\ \nu=N/N_0$ & initial number of bees, and fraction of them still in the ball & -- & --\\
$\chi=\Tref-T$ & distance of the ball below its set point & -- & K\\
$\varphi=\mathcal{H}/\nu$ & fraction of the bees present that are heating & -- & --\\
$v=-\dd T/\dd t$ & cooling rate of the ball on the plateau & -- & K\,s$^{-1}$\\[3pt]
\multicolumn{4}{@{}l}{\emph{Reference values from the literature}}\\
$P_{\text{warm}},\ P_{\text{fly}},\ P_{\text{for}}$ & heat per bee warming up, flying \cite{Esch1960} and foraging \cite{Stabentheiner2012} & \PwarmEsch, \PflightEsch, \PforagerStab & mW\\
$P_{\text{warm}}/m_b,\ P_{\text{fly}}/m_b$ & the same per kilogram of bee (warming up, flying) & \pspecWarmEsch--\pspecFlightEsch & W\,kg$^{-1}$\\
$\mathrm{CT}_{\max}$ & critical thermal maximum of \emph{Vespula} (activity, respiration) \cite{Kaefer2012} & \CTmaxActKafer, \CTmaxKafer & $^\circ$C\\[3pt]
\multicolumn{4}{@{}l}{\emph{Fitting and statistics}}\\
$n$ & number of data points in a fit & \nHos{} / \nOno & --\\
$p$ & number of fitted parameters & -- & --\\
RSS & residual sum of squares & -- & K$^2$\\
RMSE $=\sqrt{\mathrm{RSS}/n}$ & root-mean-square error: typical distance between model and data & -- & K\\
AIC $=n\ln(\mathrm{RSS}/n)+2p$ & Akaike information criterion \cite{Akaike1974}: rewards fit, penalises parameters; lower is better; for independent errors a difference above 10 is usually taken as strong support; used here only descriptively & -- & --\\
$\rho_1$ & lag-1 autocorrelation of the residuals of the best fit & \rhoBestHos{} / \rhoBestOno & --\\
$n_{\text{eff}}=n(1-\rho_1)/(1+\rho_1)$ & effective number of independent points & \nEffHos{} / \nEffOno & --\\
$t_{\text{cut}}$ & end of the part of a record used to fit, in the hold-out test & \hoCut & min\\
$r$ & Pearson correlation coefficient (\cref{sec:contrasts}) & -- & --\\[3pt]
\multicolumn{4}{@{}l}{\emph{Notation}}\\
$(x)_+$ & positive part, $\max\{x,0\}$ & -- & --\\
$\clip_{[0,a]}(x)$ & $x$ held between 0 and $a$: $\min\{a,\max\{0,x\}\}$ & -- & --\\
$\sup_{u\le t}f(u)$ & largest value of $f$ up to time $t$ (running maximum) & -- & --\\
$\partial_t,\ \partial_r$ & partial derivatives with respect to $t$ and $r$ & -- & --\\
$\propto$ & proportional to & -- & --\\
\end{longtable}}

\bibliographystyle{unsrtnat}
\bibliography{refs}
\end{document}